\documentclass[twocolumn]{autart}%
\usepackage{bbm}
\usepackage{amssymb}
\usepackage{amsmath}
\usepackage{mathrsfs}
\usepackage{amsfonts}
\usepackage{graphicx}
\usepackage{subcaption}
\usepackage{makecell}
\usepackage{xcolor}
\usepackage{booktabs}%
\usepackage{cite}
\usepackage{float}
\providecommand{\U}[1]{\protect \rule{.1in}{.1in}}
\allowdisplaybreaks[4]
\newtheorem{remark}{Remark}
\newtheorem{theorem}{Theorem}

\newtheorem{proposition}{Proposition}

\newtheorem{corollary}{Corollary}

\newtheorem{assumption}{Assumption}
\allowdisplaybreaks[4]
\begin{document}
\begin{frontmatter}
\title{Dual-Channel Source Seeking for Nonholonomic Vehicles: From Persistent Drift to Adaptive Tracking}

\thanks[footnoteinfo]{This work was supported by the National Natural Science Foundation of China
(Grant Nos. 62573155, 62125303, 62188101). Corresponding author: Bin Zhou.}

\author{Xuefei Yang}\ead{xfyang1989@163.com} { \ \ }
\author{Fantianli Dong}\ead{lilydongf@gmail.com} { \ \ }
\author{Bin Zhou}\ead{binzhou@hit.edu.cn}

\address{Center for Control Theory and Guidance Technology, Harbin Institute of Technology, China.}

\begin{abstract}
This paper proposes a dual-channel source-seeking framework for planar nonholonomic vehicles using only local scalar measurements.
To illustrate the role of translational excitation, a steering-only specialization is examined, revealing that persistent forward drift prevents the source point from being an equilibrium of the Lie-bracket averaged sensor dynamics.
By exciting both the translational and steering channels, the proposed design separates nominal drift from measurement-induced correction and yields a unified averaged representation for several source-seeking mechanisms.
Under the nonnegative-speed constraint, a positive speed offset is required and residual drift cannot be eliminated.
A reduced-coordinate analysis reveals the resulting residual motion structure and characterizes the relevant local branches and stability properties, together with a practical residual-radius bound for the original high-frequency system.
When bidirectional translational motion is available, the nominal drift is removed and the averaged sensor dynamics become gradient-like.
This structure leads to global uniform asymptotic stability of the averaged system, while the original high-frequency system achieves semi-global practical convergence.
Nonlinear measurement feedback is then introduced to regulate the effective correction gain and improve finite-frequency transient behavior.
Furthermore, an adaptive probing mechanism is developed to attenuate the leading-order probing oscillations near the source and reduce the finite-frequency residual for static sources.
The averaged adaptive system achieves global uniform asymptotic stability, and the corresponding original high-frequency system achieves semi-global practical convergence.
The adaptive framework is further extended to slowly moving sources, for which a semi-global practical tracking result is established.
Simulation results support the theoretical analysis.
\end{abstract}

\end{frontmatter}

\section{Introduction}
Robotic source seeking aims to guide a mobile sensing platform toward the
source of an unknown spatial signal field using only local signal
measurements. It has broad applications in robotic sensing and autonomous
exploration, including chemical plume tracing with autonomous underwater
vehicles \cite{chemical2005}, gas source localization and mapping in mobile
robot olfaction \cite{gas}, radioactive source search with ground and aerial
robotic platforms \cite{ren2025radioactive,radioactive}, cooperative oil-spill
source seeking with unmanned surface vehicles \cite{YAO2024106905},
underwater acoustic localization \cite{acoustic}, aquatic environmental
monitoring \cite{sukhatme2007design}, and search-and-rescue missions
\cite{azzollini2020extremum}.
These applications have motivated different algorithmic and robotic
source-seeking strategies.
Existing approaches include behavioral methods
\cite{2025behavior}, swarm-based and cooperative methods
\cite{swarm,swarm2,swarm3,cooperative1},
information-based and Bayesian planning methods
\cite{information,gaussian2},
model predictive control approaches incorporating
Gaussian process modeling and adaptive global field
exploration \cite{gaussian,gao2026distributed},
and learning or bandit-inspired methods
\cite{bandit,learning,rolf2020successive}.
These methods provide useful tools for exploration, estimation, and planning
in unknown environments. However, existing approaches are often formulated
from the perspective of search algorithms, estimation, or planning, and the
stability analysis of the resulting closed-loop system under explicit vehicle
dynamics is not always the central focus. Such stability considerations are particularly
important in safety-critical missions or applications involving resource-limited and costly robotic platforms. In addition, some approaches rely on
detailed environmental models, source estimates, or distributed measurements,
whereas in many source-seeking scenarios the vehicle may only have access to
local scalar measurements.

In this context, extremum seeking offers a useful approach to robotic source
seeking. By using small probing signals and measured output variations, it
can drive the system toward an extremum of an unknown map without requiring
an explicit analytical model or direct gradient measurements
\cite{tan2010extremum,scheinker2024100}. Since the early stability results
for extremum-seeking feedback \cite{krstic2000stability}, the methodology
has been extended in many directions, including Newton-like schemes \cite{moase2010newton},
stochastic perturbations \cite{manzie2009extremum}, and Lie-bracket averaging interpretations
\cite{durr2013lie}. It has also been
applied to a variety of real-time optimization problems, such as wind-plant
power maximization \cite{kumar2023wind}, UAV formation flight \cite{yuan2024extremum}, and energy optimization of
fuel-cell systems \cite{bizon2017energy}.
In robotic source seeking, extremum-seeking methods have also been extended
along several directions beyond the basic deterministic sinusoidal design.
Bounded-update-rate extremum seeking constrains the update rates and control
efforts while retaining a source-seeking interpretation for vehicle control
\cite{scheinker2014extremum}. Stochastic source seeking replaces
deterministic sinusoidal perturbations with filtered noise and establishes
convergence, in probability and almost surely, to a small neighborhood of the
source \cite{liu2010stochastic}. More recently, unbiased extremum-seeking
designs have been proposed to reduce or remove steady-state oscillations by
using decaying excitation or output-feedback mechanisms
\cite{yilmaz2025exponential,unbiased}. Beyond single-vehicle settings,
multi-agent extremum seeking uses coordinated measurements to infer descent
or ascent directions in unknown scalar fields \cite{KHONG20142312}.
When the sensing platform is subject to nonholonomic motion constraints, the
source-seeking behavior becomes closely tied to how the available actuation
channels are used. For a nonholonomic unicycle without position measurements,
an early extremum-seeking design tunes the forward velocity through periodic
forward--backward motion and uses averaging to establish local convergence
toward the source \cite{zhang2007source}. Stankovi\'c et al. \cite{stankovic2011lie}
further investigated translational excitation
combined with constant angular velocity.
Another representative design keeps
the forward velocity constant and tunes the angular velocity, which is more
compatible with platforms that naturally maintain forward motion. In this setting, the resulting behavior
converges to an orbit-like attractor around the
source \cite{cochran2009nonholonomic}. Torque-based nonholonomic source seeking has
also been studied for vehicles with a laterally displaced scalar sensor, where
fast oscillatory inputs and bias tuning are used to select source-centered
motions \cite{wang2026nonholonomic}. In three-dimensional settings,
underactuated vehicles have been considered by tuning attitude-related inputs
while maintaining prescribed translational motion \cite{cochran20093}.
Further developments have modified either the actuation structure or the
implementation mechanism. Speed-regulated steering-based source seeking
adjusts the forward velocity to reduce the effect of constant-speed motion,
but its limiting behavior is still described by residual rings or
source-centered attractors depending on the speed bias \cite{ghods2010speed}.
Overshoot-free steering-based source seeking
has also been investigated by Raisch and
Krsti\'c \cite{raisch2017overshoot}.
Event-triggered nonholonomic source-seeking designs
modify the conventional continuous-time
implementation through aperiodic input updates,
leading to practical convergence with less frequent
updates \cite{eventtrigger}.

Existing extremum-seeking and source-seeking studies
have established important results for general signal
fields \cite{durr2017dynamic}, including developments
addressing undesired local extrema and nonconvex
optimization \cite{suttner2024nonlocal,mimmo2024uniform}.
However, for the nonholonomic source-seeking systems
considered here, it remains of interest to establish
stability properties without restricting the signal
field to a prescribed radial or quadratic form,
while accounting for the translational and steering
control structure.
In particular, certain steering-based designs exhibit
residual sets or source-centered motions rather than
pointwise convergence to the source.
Furthermore, in practical sensing scenarios, the
source may move slowly due to environmental transport
or target motion.
Such source motion introduces additional tracking
effects that warrant consideration within the
nonholonomic source-seeking framework.
These considerations lead us to develop a dual-channel source-seeking
framework in which the translational and steering channels are excited
simultaneously. The goal is not merely to introduce an additional input, but
to expose the averaged sensor-level structure by separating the nominal drift
from the measurement-dependent correction.
This viewpoint provides a basis for
examining a steering-only specialization within
the proposed framework, which illustrates how
persistent forward motion prevents the source
point from being an equilibrium of the averaged
sensor dynamics.
It also suggests
two related implementations: a nonnegative-speed design that respects the
physical speed constraint while yielding a structured residual orbit, and a
drift-free design that removes the nominal drift when bidirectional motion is
available. Building on this averaged structure,
nonlinear measurement feedback and adaptive
probing can then be incorporated to regulate the effective correction
gain and attenuate finite-frequency probing
oscillations, and the same error-based viewpoint
can be extended from static sources to slowly
moving sources.

This paper makes the following main contributions.
First, we establish a unified dual-channel source-seeking
framework that explicitly separates nominal drift from
Lie-bracket-induced gradient corrections in the averaged
sensor dynamics. Simultaneous excitation of the translational
and steering channels generates complementary longitudinal
and transverse gradient-related corrections. A steering-only
specialization is examined within this framework to clarify
the influence of persistent forward motion and the role of
translational excitation.
Second, we investigate the stability and convergence properties
of the proposed framework under different translational
motion constraints. For the nonnegative-speed implementation,
a reduced-coordinate analysis characterizes the residual
motion structure, the associated equilibrium branches,
and their local stability, together with a practical
residual-radius bound for the original high-frequency system.
When bidirectional motion is permitted, the nominal drift
is eliminated, yielding global uniform asymptotic stability
of the averaged system and semi-global practical convergence
of the original high-frequency system under general smooth
signal-field assumptions without requiring radial symmetry.
Third, we incorporate nonlinear measurement feedback and
adaptive probing to enhance the finite-frequency behavior
of the drift-free dual-channel design. Nonlinear feedback
enables state-dependent regulation of the effective
gradient-correction gain, improving transient performance
in the tested configurations. Adaptive probing attenuates
the leading-order oscillations near static sources and
reduces the observed finite-frequency residual. The resulting
approach is further extended to slowly moving sources,
for which semi-global practical tracking is established.


\section{Preliminaries}
\subsection{Notation}

Let \(\mathbb R\) and \(\mathbb R^2\) denote the sets of real numbers and
two-dimensional real vectors, respectively. For \(x\in\mathbb R^2\),
\(|x|\) denotes the Euclidean norm. For a scalar function
\(g:[0,\infty)\to\mathbb R\), \(g\in L^1([0,\infty))\) means that
\(g\) is absolutely integrable on \([0,\infty)\). The unit circle is
denoted by \(\mathbb S^1\). For a scalar field
\(f:\mathbb R^2\to\mathbb R\), \(\nabla f(p)\) denotes the gradient of \(f\)
evaluated at \(p\). The notation \(C^2(\mathcal D,\mathbb R)\) denotes the
class of real-valued functions on \(\mathcal D\) with continuous derivatives
up to order two. For a symmetric matrix \(A\), \(A\prec0\) and \(A\succ0\)
mean that \(A\) is negative definite and positive definite, respectively.
Similarly, \(A\succeq B\) means that \(A-B\) is positive semidefinite. The
symbol \(:=\) denotes a definition.
\subsection{Vehicle and Sensor Dynamics}

Consider a planar nonholonomic vehicle operating in an unknown scalar signal
field. Let \(p(t)=(x(t),y(t))^\top\in\mathbb R^2\) denote the vehicle-center
position and let \(\theta(t)\in\mathbb R\) denote the heading angle. The vehicle
kinematics are described by
\begin{equation}
\dot p(t)=v(t)e(\theta(t)),
\qquad
\dot\theta(t)=u_\theta(t),
\label{eq:vehicle}
\end{equation}
where
\(e(\theta):=(\cos\theta,\sin\theta)^\top\)
is the unit heading vector,
\(v(t)\in\mathbb R\) is the translational velocity, and
\(u_\theta(t)\in\mathbb R\) is the angular velocity.

An onboard sensor is mounted at a fixed distance \(R>0\) ahead of the vehicle
center along the heading direction. The sensor position is therefore given by
\begin{equation}
p_s(t)=p(t)+Re(\theta(t)).
\label{eq:sensor_position}
\end{equation}

\begin{figure}[t]
    \centering
    \includegraphics[width=\linewidth]{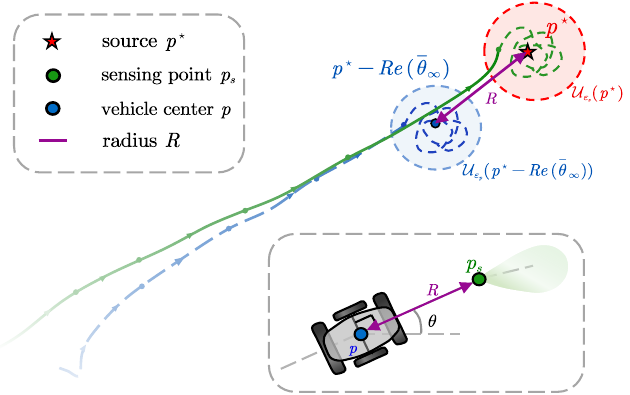}
    \caption{\small
    Geometric relationship between the sensor position \(p_s\), vehicle center
    \(p\), and source location \(p^\star\).
    }
    \label{fig:vehicle_geometry_offset}
\end{figure}

\begin{remark}
\label{rem:sensor_vehicle_relation}
Throughout this paper, the main analysis is carried out with respect to the sensor position \(p_s\), since the measurement signal is generated at the sensor location. The vehicle center \(p\) and the sensor position \(p_s\) are related by the kinematic relation
\(
p(t) = p_s(t) - R e(\theta(t)),
\)
where \(R>0\) denotes the fixed offset and \(e(\theta(t))\) is the unit heading direction.
As illustrated in Fig.~\ref{fig:vehicle_geometry_offset}, this relation
directly links the sensor position, vehicle center, and heading direction. In
particular, the neighborhoods \(U_{\varepsilon_s}(p^\star)\) and
\(U_{\varepsilon_p}(p^\star - R e(\bar\theta_\infty))\) describe the corresponding
limiting regions for the sensor position and the vehicle center, respectively.
Further details on this relationship will be discussed in the subsequent sections.
\end{remark}
Define
\(
e_\perp(\theta):=(-\sin\theta,\cos\theta)^\top
\).
Differentiating \eqref{eq:sensor_position} and using \eqref{eq:vehicle} yields
\begin{equation}
\dot p_s(t)
=
v(t)e(\theta(t))
+
Ru_\theta(t)e_\perp(\theta(t)).
\label{eq:sensor_dynamics}
\end{equation}
Equation~\eqref{eq:sensor_dynamics} shows that the sensor motion is jointly
determined by the translational and steering channels, where the sensor offset
converts steering actuation into an additional lateral sensor motion.

\subsection{Signal Field, Measurement, and Filtering}

Consider an unknown scalar signal field
\(f:\mathbb R^2\rightarrow\mathbb R\).
The onboard sensor provides only pointwise measurements of the signal intensity
\begin{equation}
J(t)=f(p_s(t)),
\label{eq:measurement}
\end{equation}
where the sensor position is given by \eqref{eq:sensor_position}. Neither an
analytical expression of \(f\) nor its gradient information is available to the
controller.
The objective is to drive the sensor position toward the source point using
only the measured signal. Here, the source is defined as a maximizer of \(f\), and the gradient-related
Lie-bracket correction follows an ascent direction; minimization is handled
by replacing \(f\) with \(-f\).

\begin{assumption}
\label{ass:regularity}
The signal field satisfies \(f\in C^2(\mathbb{R}^2)\).
\end{assumption}
\begin{assumption}
\label{ass:unique_source}
There exists a unique source point \(p^\star\in\mathbb R^2\) satisfying
\(f(p^\star)>f(p)\) for all \(p\neq p^\star\),
\(\nabla f(p)=0\iff p=p^\star\), and
\(\nabla^2f(p^\star)\prec0\).
\end{assumption}
\begin{assumption}
\label{ass:compact}
For every \(c\in f(\mathbb R^2)\) satisfying \(c<f(p^\star)\), the superlevel
set
\(
\Omega_c
:=
\{p\in\mathbb R^2:\ f(p)\ge c\}
\)
is compact.
\end{assumption}

Assumptions~\ref{ass:regularity}--\ref{ass:compact} specify the
regularity, uniqueness, and compactness conditions required for the
subsequent analysis. Unlike certain nonholonomic source-seeking
approaches based on radial or quadratic signal-field models
\cite{zhang2007source,cochran2009nonholonomic,ghods2010speed,cochran20093},
the proposed drift-free and adaptive designs accommodate nonradial
and nonquadratic signal fields without imposing such structural
restrictions. This flexibility allows consideration of diverse
spatial signal distributions, including chemical concentration,
light intensity, and other spatially varying measurement fields,
as illustrated in Fig.~\ref{fig:X3_challenging_fields}.
Furthermore, the compact-superlevel-set condition also admits
bounded fields such as Gaussian profiles that approach zero at
infinity, since it applies only to levels in the range of \(f\)
below \(f(p^\star)\). Nevertheless,
Assumption~\ref{ass:unique_source} requires a unique stationary
point, thereby excluding fields with additional local extrema.

To extract variation information from the pointwise measurement, a
first-order washout filter is introduced
\begin{equation}
\dot\xi(t)
=
-h\xi(t)+hJ(t),
\qquad h>0,
\label{eq:washout}
\end{equation}
where \(\xi(t)\in\mathbb R\) denotes the filter state. The filtered measurement
signal is defined as
\begin{equation}
Y(t)
=
J(t)-\xi(t)
=
f(p_s(t))-\xi(t).
\label{eq:filtered_signal}
\end{equation}

The filtered signal \(Y(t)\) removes the slowly varying component of the
measurement while retaining the measurement variations induced by the
source-seeking motion.
The bandwidth \(h\) affects the filtered measurement \(Y\)
and hence the performance of the adaptive probing and
moving-source tracking designs discussed in the subsequent
sections. In practical implementation, its selection should
account for source-motion dynamics, probing frequencies,
and sensitivity to high-frequency measurement noise.

\section{From Steering-Only Source Seeking to a Unified
Dual-Channel Framework}
Several existing nonholonomic source-seeking approaches employ
steering-based periodic excitation with a prescribed forward
velocity
\cite{cochran2009nonholonomic,cochran20093,eventtrigger}.
The interaction between persistent forward motion and
steering-induced corrections motivates the introduction of
an additional translational excitation channel.
Accordingly, we consider the following unified dual-channel
source-seeking framework
\begin{equation}
\begin{aligned}
v(t)
&=
v_n
+
\sqrt{\omega_v}
\bigl(
a_v\cos(\omega_v t)
+
c_v\phi(Y)\sin(\omega_v t)
\bigr),\\
u_\theta(t)
&=
u_n
+
\sqrt{\omega_\theta}
\bigl(
a_\theta\cos(\omega_\theta t)
+
c_\theta\phi(Y)\sin(\omega_\theta t)
\bigr),
\end{aligned}
\label{eq:general_dual_channel}
\end{equation}
where \(v_n,u_n\in\mathbb R\) are nominal drift terms, \(Y(t)\) is the
filtered measurement signal defined in \eqref{eq:filtered_signal}, \(a_v,c_v,a_\theta,c_\theta\ge0\), and \(\phi\in C^2(\mathbb R)\) satisfies \(\phi'(s)>0\) for all \(s\in\mathbb R\). The choice of \(\phi\) will later be used to characterize both linear and nonlinear measurement-feedback designs.
The perturbation frequencies are parameterized as
\(\omega_v=n_v\hat{\omega}\) and
\(\omega_\theta=n_\theta\hat{\omega}\), where
\(n_v,n_\theta\in\mathbb N\) satisfy \(n_v\neq n_\theta\),
and \(\hat{\omega}>0\) is a common frequency-scaling parameter.
The selection of \(\hat{\omega}\) should balance
control requirements with actuator bandwidth
and saturation constraints in practical applications.
The perturbations share a common period
\(T=2\pi/\hat{\omega}\).
The distinct integer frequencies ensure that the
cross-channel averaging coefficients vanish over this
period, leaving only the within-channel Lie-bracket
contributions in the first-order averaged dynamics.
Together with the vehicle model \eqref{eq:vehicle} and the filter dynamics
\eqref{eq:washout}, the unified closed-loop system is given by
\begin{equation}
\begin{aligned}
\dot p(t)
&=
\Bigl(
v_n
+
\sqrt{\omega_v}
\bigl(
a_v\cos(\omega_v t)
\\
&\qquad\qquad
+
c_v\phi(Y)\sin(\omega_v t)
\bigr)
\Bigr)e(\theta(t)),
\\
\dot\theta(t)
&=
u_n
+
\sqrt{\omega_\theta}
\bigl(
a_\theta\cos(\omega_\theta t)
+
c_\theta\phi(Y)\sin(\omega_\theta t)
\bigr),
\\
\dot\xi(t)
&=
-h\xi(t)+h f(p_s).
\end{aligned}
\label{eq:unified_closed_loop}
\end{equation}
For sufficiently large probing frequencies, the original
high-frequency dynamics can be approximated by the corresponding
Lie-bracket averaged system. Applying the averaging procedure
summarized in Appendix~\ref{app:lie_bracket}
to \eqref{eq:unified_closed_loop} yields
\begin{equation}
\begin{aligned}
\dot{\bar p}(t)
&=
v_n e(\bar\theta(t))
+
k_v\phi'(\bar Y)
\bigl(
\nabla f(\bar p_s)^\top e(\bar\theta(t))
\bigr)
e(\bar\theta(t)),\\
\dot{\bar\theta}(t)
&=
u_n
+
\frac{a_\theta c_\theta R}{2}
\phi'(\bar Y)
\nabla f(\bar p_s)^\top e_\perp(\bar\theta(t)),\\
\dot{\bar\xi}(t)
&=
-h\bar\xi(t)
+
h f(\bar p_s),
\end{aligned}
\label{eq:unified_lb}
\end{equation}
where
\(
\bar p_s(t)=\bar p(t)+Re(\bar\theta(t)),
\)
\(
\bar Y(t)=f(\bar p_s(t))-\bar\xi(t),
\)
and
\(
k_v=a_vc_v/2.
\)
Differentiating \(\bar p_s(t)\) along \eqref{eq:unified_lb} yields the averaged sensor dynamics
\begin{equation}
\dot{\bar p}_s(t)
=
d_0(\bar\theta(t))
+
K_\phi(\bar\theta,\bar Y)
\nabla f(\bar p_s),
\label{eq:unified_sensor_lb}
\end{equation}
where
\(
d_0(\bar\theta(t))
=
v_n e(\bar\theta(t))
+
Ru_n e_\perp(\bar\theta(t)),
\)
and
\begin{equation}
\begin{aligned}
K_\phi(\bar\theta,\bar Y)
=
\phi'(\bar Y)\Big(
&
k_v e(\bar\theta(t))e^\top(\bar\theta(t))
\\
&
+
k_\theta
e_\perp(\bar\theta(t))
e_\perp^\top(\bar\theta(t))
\Big)
\end{aligned}
\label{eq:unified_gain_matrix}
\end{equation}
with
\(
k_\theta=a_\theta c_\theta R^2/2.
\)
Equation~\eqref{eq:unified_sensor_lb} separates the averaged sensor motion
into a nominal drift component \(d_0(\bar\theta(t))\) and a
Lie-bracket-generated gradient correction term
\(K_\phi(\bar\theta,\bar Y)\nabla f(\bar p_s)\).
The translational and steering excitations generate complementary
longitudinal and transverse gradient-related corrections.
When both channels are active with \(k_v,k_\theta>0\),
the orthonormality of \(e(\bar\theta)\) and
\(e_\perp(\bar\theta)\) yields
\[
\lambda_{\min}(K_\phi)
=
\phi'(\bar Y)\min\{k_v,k_\theta\}>0
\]
for any heading angle. Consequently, when \(v_n=u_n=0\), the averaged sensor dynamics
retain a positive-definite gradient-ascent structure without
relying on nominal forward drift or persistent nominal rotation
for directional exploration.

To examine the role of translational excitation, consider the
steering-only design obtained from \eqref{eq:general_dual_channel}
by setting \(a_v=c_v=0\), \(v_n=V_c>0\), and \(u_n=0\).
Its averaged sensor dynamics are given by
\begin{equation}
\dot{\bar p}_s
=
V_c e(\bar\theta)
+
k_\theta\phi'(\bar Y)
\bigl(\nabla f(\bar p_s)^\top e_\perp(\bar\theta)\bigr)
e_\perp(\bar\theta).
\label{eq:steering_only_sensor_lb}
\end{equation}
Since \(\nabla f(p^\star)=0\), the averaged sensor velocity
at the source satisfies
\(\dot{\bar p}_s=V_c e(\bar\theta)\neq0\).
Thus, persistent forward motion prevents the source point
from being an equilibrium of the steering-only averaged
sensor dynamics.
Activating the translational excitation introduces an
additional longitudinal gradient-related correction.
However, a positive nominal velocity still produces
persistent drift, motivating the nonnegative-speed analysis
in the following section.

\section{Nonnegative-Speed Dual-Channel Source Seeking}
\label{sec:nonnegative}
For many practical platforms with forward-motion constraints, such as
fixed-wing aerial vehicles, underactuated marine vehicles, and ground vehicles
operated under no-reverse motion policies, unrestricted bidirectional
translational motion is unavailable or undesirable
\cite{fixedwing,dubins}.
Therefore, the translational velocity is required to remain nonnegative.
In this section, we consider a dual-channel design that incorporates
translational excitation while ensuring \(v(t)\ge0\).
The nonnegative-speed constraint requires a positive nominal velocity,
which retains a persistent drift in the averaged dynamics despite
the additional longitudinal gradient-related correction.

The controller is obtained from \eqref{eq:general_dual_channel} by choosing
\(
v_n=v_0>0,u_n=0,
\)
and \(a_v,c_v,a_\theta,c_\theta>0\). In this section, the measurement
feedback function \(\phi\) is selected as a bounded \(C^2\) function satisfying
\begin{equation}
\phi(0)=0,\qquad
|\phi(Y)|\le \phi_{\max},
\qquad
\phi'(Y)>0,\quad Y\in\mathbb R .
\label{eq:nonnegative_phi_conditions}
\end{equation}
The boundedness of \(\phi\)
is used to guarantee the nonnegative-speed constraint, while the positivity
of \(\phi'\) preserves the direction of the averaged Lie-bracket correction.
With the parameter choice \(v_n=v_0\), the translational input becomes
\[
v(t)
=
v_0
+
\sqrt{\omega_v}a_v\cos(\omega_v t)
+
\sqrt{\omega_v}c_v\phi(Y)\sin(\omega_v t).
\]
By \eqref{eq:nonnegative_phi_conditions} and the
Cauchy--Schwarz inequality, the translational velocity satisfies
\[
v(t)\ge
v_0-\sqrt{\omega_v}
\sqrt{a_v^2+c_v^2\phi_{\max}^2}.
\]
Thus, for \(v_0>\delta_v>0\), the prescribed speed margin
\(v(t)\ge\delta_v\) is guaranteed if
\begin{equation}
\hat\omega
\le
\hat\omega_{\max}
:=
\frac{(v_0-\delta_v)^2}
{n_v(a_v^2+c_v^2\phi_{\max}^2)}.
\label{eq:nonnegative_frequency_upper_bound}
\end{equation}
For this nonnegative-speed parameter selection, the unified averaged system
\eqref{eq:unified_lb} gives
\(
d_0(\bar\theta)
=
v_0e(\bar\theta).
\)
Differentiating
\(
\bar p_s=\bar p+Re(\bar\theta)
\)
along \eqref{eq:unified_lb} further leads to the averaged sensor dynamics
\begin{equation}
\begin{aligned}
\dot{\bar p}_s(t)
=
&\;
v_0 e(\bar\theta(t))
+
k_v\phi'(\bar Y)
\bigl(
\nabla f(\bar p_s)^\top e(\bar\theta(t))
\bigr)
e(\bar\theta(t))
\\
&+
k_\theta\phi'(\bar Y)
\bigl(
\nabla f(\bar p_s)^\top e_\perp(\bar\theta(t))
\bigr)
e_\perp(\bar\theta(t)).
\end{aligned}
\label{eq:nonnegative_sensor_expanded}
\end{equation}
Equation~\eqref{eq:nonnegative_sensor_expanded} shows that the
translational excitation introduces a longitudinal gradient-related
correction, while the positive offset \(v_0\) retains a persistent
forward drift. Consequently, the source point is not an equilibrium
of the averaged sensor dynamics. To characterize the possible
residual orbit-like motions, we introduce the following structural
assumption.
\begin{assumption}
\label{ass:radial}
There exists a unique source point \(p^\star\in\mathbb R^2\) and a function \(\psi\in C^2([0,\infty),\mathbb R)\) such that
\(
f(p)=\psi(|p-p^\star|),
\)
and, for $r>0$,
\(
\psi'(r)<0.
\)
\end{assumption}
Assumption~\ref{ass:radial} is imposed only in this
section to obtain an explicit reduced averaged
system and a verifiable characterization of the residual orbit.

For the subsequent local stability analysis, introduce the sensor error
\(q=\bar p_s-p^\star\),
and the heading-dependent coordinates
\(
\rho=q^\top e(\bar\theta),
\zeta=q^\top e_\perp(\bar\theta),
\)
with
\(
r=|q|=\sqrt{\rho^2+\zeta^2}.
\)
Since
\(
\nabla f(\bar p_s)
=
\frac{\psi'(r)}{r}q,
\)
one has
\(
\nabla f(\bar p_s)^\top e(\bar\theta)
=
\frac{\psi'(r)}{r}\rho,
\nabla f(\bar p_s)^\top e_\perp(\bar\theta)
=
\frac{\psi'(r)}{r}\zeta
\)
and
\(
\bar Y=\psi(r)-\bar\xi
\).
Define
\begin{equation}
\beta_v(r,\bar Y)
=
-k_v\phi'(\bar Y)\frac{\psi'(r)}{r}
\label{eq:beta_v}
\end{equation}
and
\begin{equation}
\beta_\theta(r,\bar Y)
=
-\frac{a_\theta c_\theta R}{2}
\phi'(\bar Y)
\frac{\psi'(r)}{r}.
\label{eq:beta_theta}
\end{equation}
Since \(\psi'(r)<0\) for \(r>0\) and \(\phi'(\bar Y)>0\), one has
\(
\beta_v(r,\bar Y)>0,
\beta_\theta(r,\bar Y)>0
\)
for \(r>0\) in this region.
Using
\(
\dot e(\bar\theta)
=
\dot{\bar\theta}e_\perp(\bar\theta)
\)
and
\(
\dot e_\perp(\bar\theta)
=
-\dot{\bar\theta}e(\bar\theta)
\),
the reduced averaged error system becomes
\begin{equation}
\begin{aligned}
\dot\rho(t)
&=
v_0
-\beta_v(r,\bar Y)\rho
-\beta_\theta(r,\bar Y)\zeta^2,
\\
\dot\zeta(t)
&=
\beta_\theta(r,\bar Y)
\zeta(\rho-R),
\\
\dot{\bar\xi}(t)
&=
-h\bar\xi+h\psi(r).
\end{aligned}
\label{eq:nonnegative_reduced_system}
\end{equation}
Therefore, the residual behavior can be analyzed through the relative
equilibria of the reduced body-frame system
\eqref{eq:nonnegative_reduced_system}. At an equilibrium, one has
\(
\bar\xi=\psi(r), \bar Y=0 .
\)
Since
\(
\dot\zeta
=
\beta_\theta(r,\bar Y)\zeta(\rho-R)
\)
and \(\beta_\theta(r,0)>0\) for \(r>0\), the equilibria can be classified into
two types.

\noindent\textbf{Axial case: \(\zeta=0\).} Then \(r=|\rho|\), and the
equilibrium condition reduces to
\(
v_0=\beta_v(|\rho|,0)\rho .
\)
Since \(v_0>0\) and \(\beta_v(r,0)>0\), any axial equilibrium must satisfy
\(\rho=\rho_0>0\), where
\begin{equation}
v_0=\beta_v(\rho_0,0)\rho_0 .
\label{eq:axial_equilibrium_condition}
\end{equation}
Each positive solution \(\rho_0\) of
\eqref{eq:axial_equilibrium_condition} gives an axial equilibrium
\begin{equation}
E_0(\rho_0)
=
\left(
\rho_0,\,
0,\,
\psi(\rho_0)
\right).
\label{eq:axial_equilibrium}
\end{equation}
At this equilibrium, the sensor-source displacement is aligned
with the heading direction, and the longitudinal gradient-related
correction balances the nominal forward drift. Since the averaged
angular velocity also vanishes, both the sensor position and
heading remain constant in the physical coordinates.
Its transverse linearization contains the eigenvalue
\begin{equation}
\lambda_\zeta
=
\beta_\theta(\rho_0,0)(\rho_0-R),
\label{eq:axial_transverse_eigenvalue}
\end{equation}
which shows that the axial branch changes its transverse stability at
\(\rho_0=R\).

\noindent\textbf{Nontrivial case: \(\zeta\neq0\).} Then
\(\dot\zeta=0\) implies
\(
\rho=R .
\)
Furthermore, \(\dot{\bar\xi}=0\) gives
\(
\bar\xi=\psi(r),
\)
and hence \(\bar Y=0\). Substituting these relations into the first equation
of \eqref{eq:nonnegative_reduced_system} yields
\(
v_0
=
\beta_v(r,0)R
+
\beta_\theta(r,0)\zeta^2 .
\)
Using \(r^2=\rho^2+\zeta^2\) and \(\rho=R\), the residual sensor radius
\(r_\star\) is determined by
\begin{equation}
v_0
=
\beta_v(r_\star,0)R
+
\beta_\theta(r_\star,0)
(r_\star^2-R^2),
\qquad
r_\star>R .
\label{eq:orbit_radius}
\end{equation}
It should be noted that the field-dependent radius \(r_\star\)
characterizes the residual orbit but is not required for
controller implementation.
Each solution \(r_\star>R\) of \eqref{eq:orbit_radius} gives two nontrivial
equilibrium branches
\begin{equation}
E_\pm
=
\left(
R,\,
\zeta_\star^\pm,\,
\psi(r_\star)
\right),
\qquad
\zeta_\star^\pm
=
\pm\sqrt{r_\star^2-R^2}.
\label{eq:nonnegative_reduced_equilibria}
\end{equation}
The two branches correspond to opposite transverse displacements
and opposite directions of rotation. Although the body-frame
coordinates remain constant, the nonzero averaged angular velocity
causes the sensor to follow a circular orbit around the source,
with radius
\(
|\bar p_s-p^\star|
=
\sqrt{R^2+(\zeta_\star^\pm)^2}
=
r_\star .
\)

Equivalently, define \(H_0(r):=\beta_v(r,0)r\) for \(r>0\), and
\(H_1(r):=\beta_v(r,0)R+\beta_\theta(r,0)(r^2-R^2)\) for \(r>R\).
Then axial equilibria exist when \(v_0\in H_0((0,\infty))\), while
nontrivial orbit-generating branches exist when
\(v_0\in H_1((R,\infty))\). Moreover, by continuous extension,
\(
\lim_{r\downarrow R}H_1(r)=H_0(R),
\)
so the nontrivial branches meet the axial branch at \(\rho=R\), where the
transverse eigenvalue \eqref{eq:axial_transverse_eigenvalue} changes sign.
For an axial equilibrium, the sign of
\(\lambda_\zeta=\beta_\theta(\rho_0,0)(\rho_0-R)\) only characterizes the
transverse direction. When \(\rho_0<R\), the transverse linearization is
stable, but local attraction to the axial equilibrium also requires
attractivity along
the invariant axial set \(\{\zeta=0\}\), namely
the \((\rho,\bar\xi)\)-subsystem.
If the linearization of this restricted subsystem is
Hurwitz, then averaged trajectories initialized in the
corresponding local basin satisfy
\(
|\bar p_s(t)-p^\star|\to\rho_0<R .
\)
Thus, this axial case already leads to a residual distance smaller than the
sensor-offset radius \(R\). When \(\rho_0>R\), the axial equilibrium is
unstable in the transverse direction and is therefore not locally attracting
for general nearby initial conditions.

Therefore, the axial branch does not
provide the residual orbit-like behavior characterized in this section, and
the following local analysis is devoted to the nontrivial branches with
\(\zeta_\star^\pm\neq0\). These branches represent the
orbit-like residual motion produced by the balance between the positive
nominal speed and the longitudinal and transverse Lie-bracket corrections. Under the present field
assumptions, \(H_1(r)=v_0\) is not required to have a globally unique solution,
and it may have zero, one, or multiple isolated solutions on \((R,\infty)\).
Hence, the local analysis is stated for a selected isolated solution
\(r_\star>R\) and the corresponding nontrivial branch \(E_\pm\). If multiple
isolated solutions exist, the same local analysis can be applied to each
branch separately. This local analysis does not require global exclusion of
axial equilibria, because \(\zeta_\star^\pm\neq0\) and hence a sufficiently
small neighborhood of \(E_\pm\) is disjoint from the axial set
\(\{\zeta=0\}\).

For the local stability analysis of each
nontrivial branch, define
\[
\beta_v^\star=\beta_v(r_\star,0),
\qquad
\beta_\theta^\star=\beta_\theta(r_\star,0),
\qquad
\psi_r^\star=\psi'(r_\star).
\]
Furthermore, let
\[
\beta_{v,r}^\star
=
\frac{\partial\beta_v}{\partial r}(r_\star,0),
\qquad
\beta_{v,Y}^\star
=
\frac{\partial\beta_v}{\partial Y}(r_\star,0),
\]
\[
\beta_{\theta,r}^\star
=
\frac{\partial\beta_\theta}{\partial r}(r_\star,0),
\qquad
\beta_{\theta,Y}^\star
=
\frac{\partial\beta_\theta}{\partial Y}(r_\star,0),
\]
and introduce
\[
G_v^\star
=
\beta_{v,r}^\star
+
\psi_r^\star\beta_{v,Y}^\star,
\qquad
G_\theta^\star
=
\beta_{\theta,r}^\star
+
\psi_r^\star\beta_{\theta,Y}^\star.
\]
Linearizing the reduced averaged system at
\(
E_\pm=(R,\zeta_\star^\pm,\psi(r_\star))
\)
gives the Jacobian matrix
\[
J_\pm
=
\begin{bmatrix}
A_\rho&A_\zeta&A_\xi\\
B&0&0\\
C&D&-h
\end{bmatrix},
\]
where
\[
A_\rho
=
-\beta_v^\star
-
\frac{R^2}{r_\star}G_v^\star
-
\frac{R(\zeta_\star^\pm)^2}{r_\star}G_\theta^\star,
\]
\[
A_\zeta
=
-
\frac{R\zeta_\star^\pm}{r_\star}G_v^\star
-
2\beta_\theta^\star\zeta_\star^\pm
-
\frac{(\zeta_\star^\pm)^3}{r_\star}G_\theta^\star,
\]
\[
A_\xi
=
R\beta_{v,Y}^\star
+
(\zeta_\star^\pm)^2\beta_{\theta,Y}^\star,
\]
\[
B
=
\beta_\theta^\star\zeta_\star^\pm,
\qquad
C
=
\frac{h\psi_r^\star R}{r_\star},
\qquad
D
=
\frac{h\psi_r^\star\zeta_\star^\pm}{r_\star}.
\]
The characteristic polynomial of \(J_\pm\) is
\[
\chi_\pm(s)
=
s^3+\alpha_2^\pm s^2+\alpha_1^\pm s+\alpha_0^\pm,
\]
where
\(
\alpha_2^\pm
=
h-A_\rho,
\alpha_1^\pm
=
-A_\rho h-A_\zeta B-A_\xi C,
\)
and
\(
\alpha_0^\pm
=
-B(A_\zeta h+A_\xi D).
\)
Each nontrivial reduced equilibrium \(E_\pm\) corresponds
to the following set in the complete averaged state space:
\begin{equation}
\begin{aligned}
\mathcal O_\pm
=\bigl\{
(\bar p_s,\bar\theta,\bar\xi):\;&
(\bar p_s-p^\star)^\top e(\bar\theta)=R,\\
&
(\bar p_s-p^\star)^\top e_\perp(\bar\theta)
=\zeta_\star^\pm,\\
&
\bar\xi=\psi(r_\star),\
\bar\theta\in\mathbb S^1
\bigr\}.
\end{aligned}
\label{eq:nonnegative_orbit_set}
\end{equation}
The following result establishes the local stability
of the reduced equilibria and their corresponding
orbit sets.
\begin{proposition}
\label{prop:nonnegative_averaged_orbit}
Consider the averaged system
\eqref{eq:unified_lb}
with the nonnegative-speed parameter selection
\(v_n=v_0>0\) and \(u_n=0\).
Suppose Assumption~\ref{ass:radial} holds, condition
\eqref{eq:nonnegative_phi_conditions} is satisfied, and the orbit-radius equation
\eqref{eq:orbit_radius} admits an isolated solution \(r_\star>R\). For either selected nontrivial branch
\(
E_\pm
=
(R,\zeta_\star^\pm,\psi(r_\star)),
\)
if the coefficients of the characteristic polynomial of \(J_\pm\) satisfy
\begin{equation}
\alpha_2^\pm>0,
\alpha_1^\pm>0,
\alpha_0^\pm>0,
\alpha_2^\pm\alpha_1^\pm>\alpha_0^\pm,
\label{eq:nonnegative_RH_conditions}
\end{equation}
then \(E_\pm\) is locally exponentially stable for the reduced averaged
system \eqref{eq:nonnegative_reduced_system}.
Moreover, the corresponding set \(\mathcal O_\pm\)
defined in \eqref{eq:nonnegative_orbit_set} is locally exponentially stable for the
complete averaged system.
Consequently, for every averaged trajectory initialized
sufficiently close to \(\mathcal O_\pm\), one has
\begin{equation}
\lim_{t\to\infty}|\bar p_s(t)-p^\star|=r_\star,
\qquad
\lim_{t\to\infty}\bar\xi(t)=\psi(r_\star).
\label{eq:nonnegative_averaged_residual_limits}
\end{equation}
\end{proposition}
\noindent\textit{Proof.}
For the selected nontrivial branch \(E_\pm\), the matrix \(J_\pm\) is the Jacobian of the reduced averaged system
\eqref{eq:nonnegative_reduced_system} at \(E_\pm\). Under
\eqref{eq:nonnegative_RH_conditions}, the characteristic polynomial of \(J_\pm\) satisfies the Routh--Hurwitz
criterion. Hence, \(J_\pm\) is Hurwitz,
and \(E_\pm\) is locally exponentially stable in the reduced coordinates by
Lyapunov's indirect method.
Consequently, there exist constants \(C,\lambda>0\)
and a neighborhood of \(E_\pm\) such that
\[
|z(t)-E_\pm|
\le
Ce^{-\lambda(t-t_0)}|z(t_0)-E_\pm|,
\qquad
z=(\rho,\zeta,\bar\xi).
\]
To establish stability of the complete averaged system,
consider the coordinate transformation
\(
\bar p_s-p^\star
=
\rho e(\bar\theta)+\zeta e_\perp(\bar\theta).
\)
This transformation is smooth and invertible for each
\(\bar\theta\in\mathbb S^1\).
Since \(z=E_\pm\) is an equilibrium of the reduced
system, \(\mathcal O_\pm\) is invariant under the
complete averaged dynamics. It is also compact,
as \(\bar\theta\) evolves on \(\mathbb S^1\).
Let \(X=(\bar p_s,\bar\theta,\bar\xi)\).
By the orthonormality of \(e(\bar\theta)\) and
\(e_\perp(\bar\theta)\), together with the smoothness
of the coordinate transformation, there exists
\(L\ge1\) such that, in a neighborhood of
\(\mathcal O_\pm\),
\[
L^{-1}|z-E_\pm|
\le
\operatorname{dist}(X,\mathcal O_\pm)
\le
|z-E_\pm|.
\]
Combining this relation with the reduced exponential
estimate gives
\[
\operatorname{dist}(X(t),\mathcal O_\pm)
\le
LCe^{-\lambda(t-t_0)}
\operatorname{dist}(X(t_0),\mathcal O_\pm).
\]
Therefore, \(\mathcal O_\pm\) is locally
exponentially stable for the complete averaged system.
Since every point of \(\mathcal O_\pm\) satisfies
\(
|\bar p_s-p^\star|=r_\star
\)
and
\(
\bar\xi=\psi(r_\star),
\)
the limits in \eqref{eq:nonnegative_averaged_residual_limits}
follow directly.
This completes the proof.

Based on the local exponential stability of the compact
averaged orbit set \(\mathcal O_\pm\), we next establish
the corresponding practical stability result for the
original high-frequency system.

\begin{theorem}
\label{thm:nonnegative_original_orbit}
Consider the original system \eqref{eq:unified_closed_loop} with
\(v_n=v_0>0\), \(u_n=0\) under Assumption~\ref{ass:radial}.
Suppose \eqref{eq:nonnegative_phi_conditions} and
\eqref{eq:nonnegative_RH_conditions} in
Proposition~\ref{prop:nonnegative_averaged_orbit}
hold, and let \(r_\star>R\) satisfy \eqref{eq:orbit_radius}.
For the corresponding locally exponentially stable
averaged orbit set \(\mathcal O_\pm\) defined in
\eqref{eq:nonnegative_orbit_set}, there exists a
sufficiently small \(\delta>0\) such that, for given
tolerances \(\varepsilon_r,\varepsilon_\xi>0\),
there exists a threshold
\(\hat\omega^\star(\varepsilon_r,\varepsilon_\xi,\delta)>0\).
If
\[
\hat\omega^\star(\varepsilon_r,\varepsilon_\xi,\delta)
\le \hat\omega_{\max},
\]
where \(\hat\omega_{\max}\) is defined in
\eqref{eq:nonnegative_frequency_upper_bound},
then, for every
\(
\hat\omega\in
[\hat\omega^\star,\hat\omega_{\max}]
\),
the high-frequency trajectory initialized sufficiently
close to \(\mathcal O_\pm\), namely
\[
\operatorname{dist}
\bigl(X_{\rm HF}(t_0),\mathcal O_\pm\bigr)<\delta,
\qquad
X_{\rm HF}=(p_s,\theta,\xi),
\]
satisfies
\[
\limsup_{t\rightarrow\infty}
\left|
|p_s(t)-p^\star|-r_\star
\right|
\le
\varepsilon_r
\]
and
\[
\limsup_{t\rightarrow\infty}
\left|
\xi(t)-\psi(r_\star)
\right|
\le
\varepsilon_\xi .
\]
\end{theorem}

\noindent\textit{Proof.}
By Proposition~\ref{prop:nonnegative_averaged_orbit},
the compact invariant orbit set \(\mathcal O_\pm\)
is locally exponentially stable for the complete
Lie-bracket averaged system.
Since the closed-loop vector fields are
\(2\pi\)-periodic in the heading angle,
the local finite-time approximation estimates
can be chosen uniformly over
\(\bar\theta\in\mathbb S^1\).
The stability-transfer argument is therefore
applied in the corresponding periodic
heading coordinates.
Applying the local practical stability result
\cite[Theorem~2]{durr2013lie}, for any prescribed
\(\varepsilon_r,\varepsilon_\xi>0\) and a sufficiently
small initial neighborhood of \(\mathcal O_\pm\),
there exists
\(\hat\omega^\star(\varepsilon_r,\varepsilon_\xi,\delta)>0\)
such that, whenever
\(\hat\omega\ge\hat\omega^\star\),
the high-frequency trajectories satisfy
\[
\limsup_{t\to\infty}
\operatorname{dist}(X_{\rm HF}(t),\mathcal O_\pm)
\le
\min\{\varepsilon_r,\varepsilon_\xi\}.
\]
On the other hand, the nonnegative-speed constraint
requires
\(\hat\omega\le\hat\omega_{\max}\).
Hence, both requirements can be satisfied whenever
\(\hat\omega^\star\le\hat\omega_{\max}\).
By the definition of \(\mathcal O_\pm\), every point
on this set satisfies
\(
|p_s-p^\star|=r_\star
\) and
\(
\xi=\psi(r_\star).
\)
Consequently,
\[
\begin{aligned}
\left||p_s-p^\star|-r_\star\right|
&\le
\operatorname{dist}(X_{\rm HF},\mathcal O_\pm),\\
|\xi-\psi(r_\star)|
&\le
\operatorname{dist}(X_{\rm HF},\mathcal O_\pm).
\end{aligned}
\]
The stated ultimate bounds follow directly.
This completes the proof.

\begin{remark}
For a fixed offset \(v_0\), the nonnegative-speed constraint imposes the
upper frequency bound \eqref{eq:nonnegative_frequency_upper_bound}, whereas
the Lie-bracket approximation requires the probing frequency to be above
\(\hat\omega^\star\).
As stated in Theorem~\ref{thm:nonnegative_original_orbit},
the practical stability result applies when
\(
\hat\omega^\star\le\hat\omega_{\max}.
\)
The lower threshold depends on the controller parameters,
the unknown signal field, the local stability margin of
the selected averaged orbit, and the prescribed accuracy
and initial neighborhood.
Since the controller parameters influence both frequency bounds,
their compatibility must be considered alongside the
Routh--Hurwitz conditions, which characterize the local
stability of the averaged orbit.
Under the present assumptions, however, a nonempty
feasible frequency interval cannot be guaranteed in general.
Nevertheless, the speed-admissible upper bound can be
maximized through a suitable choice of excitation amplitudes.
For a fixed longitudinal Lie-bracket gain
\(k_v=a_vc_v/2>0\), the bound in
\eqref{eq:nonnegative_frequency_upper_bound}
is maximized when \(a_v=c_v\phi_{\max}\).
This choice relaxes the speed constraint while preserving
the longitudinal averaged gain.
\end{remark}

\section{Drift-Free Dual-Channel Source Seeking}
\label{sec:driftfree}
\subsection{Drift-Free Dual-Channel Design}
Section~\ref{sec:nonnegative} shows that,
although the nonnegative-speed implementation
improves gradient utilization through
the dual-channel structure, the admissibility constraint necessarily introduces a persistent drift, which leads to orbit-like rather than pointwise convergence to the source.
For platforms that admit bidirectional motion, this limitation is no longer fundamental. Typical examples include differential-drive mobile robots, whose longitudinal
velocity can be reversed, and omnidirectional ground vehicles, whose planar
translational velocity can be assigned in arbitrary directions
\cite{siegwart2011introduction,lynch2017modern}. In these cases, the translational channel is fully controllable in both directions, allowing the removal of the nominal drift without violating physical constraints.

Motivated by this, in this section we consider the drift-free dual-channel implementation
as a special case of the unified closed-loop system
\eqref{eq:unified_closed_loop} by selecting
\(
v_n=0,\quad u_n=0,
\)
while retaining
\(
a_v,c_v,a_\theta,c_\theta>0.
\)
Under this parameter selection, the nonoscillatory drift component in the
unified averaged dynamics vanishes, i.e.,
\(
d_0(\bar\theta)\equiv0,
\)
and the averaged behavior is fully determined by the
Lie-bracket-induced correction terms generated by the translational and
steering channels.
In this case, the drift-free
averaged sensor dynamics become
\begin{equation}
\dot{\bar p}_s(t)
=
K_\phi(\bar\theta,\bar Y)
\nabla f(\bar p_s),
\label{eq:driftfree_sensor_lb}
\end{equation}
where \(K_\phi\) is defined in
\eqref{eq:unified_gain_matrix}.
Since \(e(\bar\theta)\) and \(e_\perp(\bar\theta)\) are orthonormal, the
conditions \(\phi'(\bar Y)>0\), \(k_v>0\), and \(k_\theta>0\) imply
\(K_\phi(\bar\theta,\bar Y)\succ0\).
As in the preceding section, we first analyze the stability of the
averaged system.
Define the complete averaged target set
\begin{equation}
\mathcal S^\star
=
\left\{
(\bar p_s,\bar\theta,\bar\xi):
\bar p_s=p^\star,\;
\bar\xi=f(p^\star),\;
\bar\theta\in\mathbb S^1
\right\}.
\label{eq:driftfree_target_set}
\end{equation}
\begin{proposition}
\label{prop:driftfree_convergence}
Consider the averaged system \eqref{eq:unified_lb} with
\(
v_n=0, u_n=0 .
\)
Suppose Assumptions~\ref{ass:regularity}--\ref{ass:compact} hold.
Then the complete target set \(\mathcal S^\star\) defined in
\eqref{eq:driftfree_target_set} is globally uniformly
asymptotically stable for the averaged system.
In particular,
\begin{equation}
\lim_{t\to\infty}\bar p_s(t)=p^\star,
\qquad
\lim_{t\to\infty}\bar\xi(t)=f(p^\star).
\label{eq:driftfree_averaged_limits}
\end{equation}
\end{proposition}

\noindent\textit{Proof.}
Consider the Lyapunov function
\(
V(\bar p_s)
=
f(p^\star)-f(\bar p_s).
\)
Differentiating \(V\) along \eqref{eq:driftfree_sensor_lb} gives
\begin{equation}
\dot V
=
-\nabla f(\bar p_s)^\top
K_\phi(\bar\theta,\bar Y)
\nabla f(\bar p_s).
\label{eq:driftfree_lyapunov}
\end{equation}
Since \(K_\phi(\bar\theta,\bar Y)\) is positive definite, one has
\(\dot V\le0\), with equality if and only if
\(
\nabla f(\bar p_s)=0.
\)
By Assumption~\ref{ass:unique_source}, this occurs only at
\(\bar p_s=p^\star\).
Since \(V(\bar p_s(t))\) is nonincreasing, equivalently,
\(f(\bar p_s(t))\ge f(\bar p_s(t_0))\) for all \(t\ge t_0\). Hence
\(\bar p_s(t)\) remains in the initial superlevel set
\[
\Omega_{c_0}
=
\{p\in\mathbb R^2:\ f(p)\ge c_0\},
\qquad
c_0=f(\bar p_s(t_0)).
\]
By Assumption~\ref{ass:compact}, \(\Omega_{c_0}\) is compact. Therefore,
\(\bar p_s(t)\) is bounded along the averaged trajectory. The filter
dynamics \eqref{eq:washout}
then imply that \(\bar\xi(t)\) is bounded. Moreover, the averaged dynamics
depend on the heading only through \(e(\bar\theta)\) and
\(e_\perp(\bar\theta)\), and therefore the heading is understood modulo
\(2\pi\), i.e., \(e(\bar\theta)\in\mathbb S^1\). Consequently,
the complete averaged trajectory is contained
in the compact set
\(
\Omega_{c_0}\times\mathbb S^1\times I_\xi
\)
for some compact interval \(I_\xi\subset\mathbb R\).
On \(\{\dot V=0\}\), one has
\(\bar p_s=p^\star\), and the filter dynamics
reduce to
\(\dot{\bar\xi}=-h(\bar\xi-f(p^\star))\).
Thus, the largest invariant set supporting
bounded complete trajectories is
\(\mathcal S^\star\).
LaSalle's invariance principle then yields
\(
\lim_{t\to\infty}\bar p_s(t)=p^\star.
\)
By the continuity of \(f\),
\(
\lim_{t\to\infty} f(\bar p_s(t))=f(p^\star).
\)
The filter component of \eqref{eq:unified_lb} then implies
\(
\lim_{t\to\infty}\bar\xi(t)=f(p^\star).
\)

For any compact initial condition set \(\mathcal K\),
the preceding boundedness arguments yield a common
compact region containing the corresponding averaged
trajectories. Since \(\phi'(\bar Y)>0\) and
\(k_v,k_\theta>0\), there exists \(\lambda_K>0\)
such that
\(\dot V\le-\lambda_K|\nabla f(\bar p_s)|^2\).
By Assumption~\ref{ass:unique_source},
the gradient is bounded away from zero on compact
subsets excluding \(p^\star\). Together with the
positive definiteness and nonincreasing property
of \(V\), this establishes uniform stability and
attractivity of the sensor position on compact
initial condition sets.
For the filter error
\(\tilde\xi=\bar\xi-f(p^\star)\), one has
\(\dot{\tilde\xi}=-h\tilde\xi-hV(\bar p_s)\).
The variation-of-constants formula and the
monotonicity of \(V\) give
\[
\begin{aligned}
|\tilde\xi(t)|
\le {}&
e^{-h(t-t_0)}|\tilde\xi(t_0)|\\
&+
\bigl(1-e^{-h(t-t_0)}\bigr)V(\bar p_s(t_0)).
\end{aligned}
\]
This estimate ensures uniform stability of the
filter error jointly with the sensor-position error.
Moreover, the uniform convergence of \(V(\bar p_s(t))\)
to zero on compact initial condition sets and the
exponential stability of the filter imply uniform
convergence of \(\tilde\xi(t)\) to zero.
Since the heading is a free coordinate of
\(\mathcal S^\star\), no limiting orientation
is required. Consequently, \(\mathcal S^\star\)
is globally uniformly asymptotically stable
for the complete averaged system.
This completes the proof.

The global uniform asymptotic stability of the complete
averaged target set \(\mathcal S^\star\) established in
Proposition~\ref{prop:driftfree_convergence}
provides the basis for the practical stability analysis
of the original high-frequency system.
\begin{theorem}
\label{thm:driftfree_practical}
Consider the original system \eqref{eq:unified_closed_loop} with
\(
v_n=0, u_n=0 .
\)
Suppose Assumptions~\ref{ass:regularity}--\ref{ass:compact} hold.
Then, for any compact initial condition set \(\mathcal K\)
and any prescribed \(\varepsilon_s,\varepsilon_\xi>0\),
there exists a sufficiently large
\(
\hat{\omega}^\star
=
\hat{\omega}^\star(\varepsilon_s,\varepsilon_\xi,\mathcal K)>0
\)
such that, for all
\(\hat{\omega}\ge\hat{\omega}^\star\), one has
\[
\limsup_{t\to\infty}
|p_s(t)-p^\star|
\le
\varepsilon_s
\]
and
\[
\limsup_{t\to\infty}
|\xi(t)-f(p^\star)|
\le
\varepsilon_\xi .
\]
\end{theorem}
\noindent\textit{Proof.}
By Proposition~\ref{prop:driftfree_convergence},
the complete averaged target set \(\mathcal S^\star\)
is globally uniformly asymptotically stable.
Although the stability-transfer results in
\cite{durr2013lie} are formulated in Euclidean
coordinates, their proof arguments extend to
the periodic heading coordinate.
Indeed, the \(2\pi\)-periodicity of the
closed-loop vector fields ensures uniform
finite-time approximation bounds over
\(\mathbb S^1\) on compact state sets.
Combined with the uniform asymptotic stability
of \(\mathcal S^\star\), these estimates allow
the practical stability argument to be
applied successively over finite time
intervals.
Applying \cite[Theorem~3]{durr2013lie}, for any compact
initial condition set \(\mathcal K\) and prescribed
\(\varepsilon_s,\varepsilon_\xi>0\), there exists
\(\hat\omega^\star=
\hat\omega^\star(\varepsilon_s,\varepsilon_\xi,\mathcal K)>0\)
such that, for all \(\hat\omega\ge\hat\omega^\star\),
\[
\limsup_{t\to\infty}
\operatorname{dist}(X_{\rm HF}(t),\mathcal S^\star)
\le \min\{\varepsilon_s,\varepsilon_\xi\},
\]
where \(X_{\rm HF}=(p_s,\theta,\xi)\).
By the definition of \(\mathcal S^\star\),
both \(|p_s-p^\star|\) and \(|\xi-f(p^\star)|\)
are bounded above by
\(\operatorname{dist}(X_{\rm HF},\mathcal S^\star)\).
The stated ultimate bounds follow directly.
This completes the proof.

Based on the geometric relation established in
Remark~\ref{rem:sensor_vehicle_relation}, the corresponding vehicle-center behavior of the
drift-free design is characterized below.
\begin{corollary}
\label{cor:driftfree_theta_limit}
Suppose Assumptions~\ref{ass:regularity}--\ref{ass:compact} hold.
Then, there exists a constant
\(\bar\theta_\infty\)
such that
\(
\lim_{t\to\infty}\bar\theta(t)=\bar\theta_\infty
\)
and
\(
\lim_{t\to\infty}\bar p(t)
=
p^\star-Re(\bar\theta_\infty).
\)
\end{corollary}

\noindent\textit{Proof.}
By Proposition~\ref{prop:driftfree_convergence}, the averaged sensor-filter
dynamics satisfy the convergence result in
\eqref{eq:driftfree_averaged_limits}.
Since \(f\in C^2\) and \(\nabla^2f(p^\star)\prec0\),
there exist constants \(0<l\le L\) and a neighborhood
of \(p^\star\) such that
\(-LI\preceq\nabla^2f(p)\preceq-lI\).
For the Lyapunov function \(V\) in the proof of
Proposition~\ref{prop:driftfree_convergence},
this implies
\(\frac{l}{2}|\bar p_s-p^\star|^2
\le V\le\frac{L}{2}|\bar p_s-p^\star|^2\)
and
\(|\nabla f(\bar p_s)|\ge l|\bar p_s-p^\star|\)
locally. A sufficiently small sublevel set of \(V\)
contained in this neighborhood is positively invariant
since \(\dot V\le0\).
The compactness of the initial superlevel set and
the stable filter dynamics ensure that \(\bar Y\)
remains bounded. Since \(\phi'>0\), there exists
\(\underline\phi'>0\) such that
\(K_\phi(\bar\theta,\bar Y)\succeq k_0I\),
where \(k_0=\underline\phi'\min\{k_v,k_\theta\}>0\),
uniformly in \(\bar\theta\).
Consequently,
\[
\dot V
\le-k_0l^2|\bar p_s-p^\star|^2
\le-\frac{2k_0l^2}{L}V.
\]
By Proposition~\ref{prop:driftfree_convergence},
the trajectory eventually enters this invariant
neighborhood, implying exponential convergence
of \(\bar p_s\) to \(p^\star\).
Moreover, the averaged heading dynamics satisfy
\(
|\dot{\bar\theta}|
\le C|\nabla f(\bar p_s)|
\le CL|\bar p_s-p^\star|
\)
locally for some \(C>0\).
Hence, \(\dot{\bar\theta}\in L^1([0,\infty))\),
and \(\bar\theta(t)\) converges to a finite limit
\(\bar\theta_\infty\).
Using the geometric relation
\(
\bar p
=
\bar p_s-Re(\bar\theta),
\)
together with
\(
\lim_{t\to\infty}\bar p_s(t)=p^\star
\)
and
\(
\lim_{t\to\infty}\bar\theta(t)=\bar\theta_\infty,
\)
one obtains
\[
\lim_{t\to\infty}\bar p(t)
=
p^\star-Re(\bar\theta_\infty).
\]
This completes the proof.

\subsection{Nonlinear Shaping Design}

The drift-free averaged dynamics introduced
in Section~\ref{sec:driftfree} are given by
\eqref{eq:driftfree_sensor_lb}, where the gain matrix
\(K_\phi(\bar\theta,\bar Y)\) is defined in
\eqref{eq:unified_gain_matrix}. Although the drift-free design removes the
persistent drift term, the correction strength still requires further
regulation according to the measurement consistency signal \(\bar Y\).
Linear feedback, such as \(\phi(s)=s\), or constant gain adjustment through
\(k_v\) and \(k_\theta\), only provides uniform scaling of the Lie-bracket
correction and does not introduce state-dependent gain modulation.
Therefore, a nonlinear measurement-feedback function
can be introduced to modulate
the correction strength through the state-dependent factor
\(\phi'(\bar Y)\), where
\(\bar Y=f(\bar p_s)-\bar\xi\) represents the discrepancy between the current
measurement and its filtered estimate. Consequently, the effective
Lie-bracket gain varies with the operating state while preserving the
dual-channel structure.
Motivated by this property, we consider shaping functions satisfying
\begin{equation}
\phi\in C^2(\mathbb R),
\quad
\phi(0)=0,
\quad
\phi'(s)>0,\quad \forall s\in\mathbb R .
\label{eq:shaping_function_conditions}
\end{equation}
To explicitly characterize the amplification effect introduced by nonlinear
shaping, the gain matrix can be decomposed as
\(
K_\phi(\bar\theta,\bar Y)
=
\phi'(\bar Y)K_{\rm linear}(\bar\theta),
\)
where
\(
K_{\rm linear}(\bar\theta)
=
k_v e(\bar\theta)e^\top(\bar\theta)
+
k_\theta e_\perp(\bar\theta)e_\perp^\top(\bar\theta).
\)
Therefore, on any set \(\mathcal S\) where
\(\phi'(\bar Y)\ge\gamma>1\), one has
\(K_\phi(\bar\theta,\bar Y)\succeq
\gamma K_{\rm linear}(\bar\theta)\).
Hence, nonlinear shaping provides a state-dependent amplification of the
Lie-bracket correction, whereas linear feedback or constant gain adjustment
only yields uniform scaling independent of the operating state.

Beyond the averaged-system analysis, practical implementations operate with
finite perturbation frequencies. Under this finite-frequency condition,
nonlinear shaping can improve the transient response by increasing the
measurement-induced correction when \(\phi'(\bar Y)\) is large. This effect is
a pointwise gain modulation in the averaged dynamics. It does not imply a
strict analytical ordering of arrival times, because different choices of
\(\phi\) lead to different evolutions of \(\bar Y\), \(\bar\theta\), and
\(\bar\xi\). Compared with linear feedback or constant-gain designs under the
same parameter setting, the resulting trajectories enter the target region
earlier in the tested simulation cases. For a fixed frequency \(\hat{\omega}\)
and a prescribed finite time interval, nonlinear shaping yields a larger
finite-horizon numerical success set, namely a larger set of initial
conditions that enter a prescribed neighborhood of the source within the
given time horizon, as demonstrated in
Fig.~\ref{fig:x4_nonlinear_shaping}. This numerical success set should not be
interpreted as an invariant basin of attraction. Instead, it illustrates
improved finite-time reachability under practical finite-frequency
implementation, while preserving the asymptotic stability properties of the
averaged system.
\section{Adaptive Probing for Residual Reduction}
In finite-frequency implementations, persistent oscillatory probing signals
remain present, which inevitably introduce a residual neighborhood around the
source.
A common approach to reduce this residual effect is to gradually decrease the
probing intensity during the source-seeking process. However, a purely
time-dependent decay law cannot reflect the actual convergence state of the
system, since the elapsed time does not necessarily indicate whether the
sensor has entered the effective source-seeking region. As a result, the
probing amplitude may decay prematurely and weaken the correction mechanism
before sufficient convergence is achieved. To address this limitation, in this section we introduce a measurement-driven
adaptation mechanism that adjusts the probing intensity according to the
source-seeking state through the filtered measurement signal \(Y\).

The adaptation factor is selected as a smooth bounded function satisfying the
following conditions for a prescribed \(0<\varepsilon<1\):
\begin{equation}
\begin{aligned}
\rho_\varepsilon(Y)
&=
\varepsilon+(1-\varepsilon)\sigma_\rho(Y^2),
\\
\sigma_\rho(0)
&=0,
\qquad
0\le \sigma_\rho(s)<1,
\\
\sigma_\rho'(s)
&>0,
\qquad s\ge0 .
\end{aligned}
\label{eq:adaptive_factor_condition}
\end{equation}
Then \(\rho_\varepsilon\in C^2(\mathbb R)\),
\(\rho_\varepsilon(0)=\varepsilon\), and
\(\varepsilon\le\rho_\varepsilon(Y)<1\) for all \(Y\in\mathbb R\).
Moreover, \(\rho_\varepsilon(Y)\) increases with \(|Y|\).
Based on the unified closed-loop system
\eqref{eq:unified_closed_loop}, the adaptive implementation is formulated as
\begin{equation}
\begin{aligned}
\dot p(t)
={}&
\Bigg[
\sqrt{\omega_v}
\left(
a_v\rho_\varepsilon(Y)\cos(\omega_v t)
\right.
\\
&\left.
\qquad\qquad
+
\frac{c_v\phi(Y)}
{\rho_\varepsilon(Y)}
\sin(\omega_v t)
\right)
\Bigg]
e(\theta(t)),
\\[1mm]
\dot\theta(t)
={}&
\sqrt{\omega_\theta}
\left(
a_\theta\rho_\varepsilon(Y)
\cos(\omega_\theta t)
\right.
\\
&\left.
\qquad\qquad
+
\frac{c_\theta\phi(Y)}
{\rho_\varepsilon(Y)}
\sin(\omega_\theta t)
\right),
\\[1mm]
\dot\xi(t)
={}&
-h\xi(t)+h f(p_s).
\end{aligned}
\label{eq:adaptive_closed_loop}
\end{equation}
This nonlinear modulation preserves the dual-channel Lie-bracket mechanism
while adjusting the excitation level according to the measurement
consistency signal \(Y\). The resulting implementation allows the probing
intensity to vary with the source-seeking state while maintaining the
underlying Lie-bracket correction structure.

For a fixed \(\varepsilon>0\), the adaptation factor
\(\rho_\varepsilon(Y)\) is bounded away from zero by construction.
Together with the smoothness of \(\phi\) and
\(\rho_\varepsilon\),
the adaptive vector fields
are bounded on compact state sets.
Therefore, the same Lie-bracket averaging procedure as
before can be applied to the adaptive implementation, yielding the averaged
adaptive dynamics
\begin{equation}
\begin{aligned}
\dot{\bar p}(t)
={}&
\Gamma_\rho(\bar Y)
\Bigl(
k_v
\nabla f(\bar p_s)^\top e(\bar\theta(t))
\Bigr)
e(\bar\theta(t)),
\\
\dot{\bar\theta}(t)
={}&
\frac{a_\theta c_\theta R}{2}
\Gamma_\rho(\bar Y)
\nabla f(\bar p_s)^\top
e_\perp(\bar\theta(t)),
\\
\dot{\bar\xi}(t)
={}&
-h\bar\xi(t)
+
h f(\bar p_s),
\end{aligned}
\label{eq:adaptive_lb}
\end{equation}
where
\[
\Gamma_\rho(s)
=
\phi'(s)
-
2\phi(s)
\frac{\rho_\varepsilon'(s)}
{\rho_\varepsilon(s)} .
\]
Consequently, the averaged sensor dynamics become
\begin{equation}
\dot{\bar p}_s(t)
=
K_\rho(\bar\theta,\bar Y)
\nabla f(\bar p_s),
\label{eq:adaptive_avg_sensor}
\end{equation}
where
\(
K_\rho(\bar\theta,\bar Y)
=
\Gamma_\rho(\bar Y)
\left(
k_v e(\bar\theta)e^\top(\bar\theta)
+
k_\theta
e_\perp(\bar\theta)
e_\perp^\top(\bar\theta)
\right).
\)

Compared with the drift-free design, the adaptive mechanism preserves the
gradient structure of the averaged dynamics while introducing a
state-dependent modulation of the scalar Lie-bracket gain through
\(\Gamma_\rho(\bar Y)\). Since \(\Gamma_\rho(\bar Y)\) is determined by the
shaping function \(\phi\) and the adaptation factor
\(\rho_\varepsilon\), we require that,
\begin{equation}
\Gamma_\rho(s)>0 .
\label{eq:adaptive_gain_condition}
\end{equation}
This condition guarantees that the effective Lie-bracket gain remains
positive and the ascent direction of the averaged correction is preserved.
\begin{remark}
An admissible feedback pair can be constructed by
selecting \(\rho_\varepsilon\) satisfying
\eqref{eq:adaptive_factor_condition} and defining
\(\phi(Y)=\rho_\varepsilon^2(Y)
\int_0^Y \kappa_\rho/\rho_\varepsilon(s)\,ds\),
where \(\kappa_\rho>0\).
This yields \(\Gamma_\rho(Y)=\kappa_\rho\rho_\varepsilon(Y)>0\),
satisfying \eqref{eq:adaptive_gain_condition}.
\end{remark}
The stability of the averaged system is
analyzed in the following proposition.

\begin{proposition}
\label{prop:adaptive_convergence}
Consider the averaged system
\eqref{eq:adaptive_lb}.
Suppose Assumptions~\ref{ass:regularity}--\ref{ass:compact} hold and let
conditions
\eqref{eq:shaping_function_conditions},
\eqref{eq:adaptive_factor_condition},
\eqref{eq:adaptive_gain_condition}
be satisfied.
Then the complete averaged target set
\(\mathcal S^\star\) defined in
\eqref{eq:driftfree_target_set}
is globally uniformly asymptotically stable.
In particular,
one has
\begin{equation}
\lim_{t\to\infty}\bar p_s(t)=p^\star,
\qquad
\lim_{t\to\infty}\bar\xi(t)=f(p^\star).
\label{eq:adaptive_averaged_convergence}
\end{equation}
\end{proposition}

\noindent\textit{Proof.}
By \eqref{eq:adaptive_gain_condition}, the adaptive
gain matrix \(K_\rho(\bar\theta,\bar Y)\) is positive
definite. As in the proof of
Proposition~\ref{prop:driftfree_convergence},
the compactness of the initial superlevel set and
the boundedness of the filter state ensure that
\(\bar Y\) remains in a compact interval.
Since \(\Gamma_\rho\) is continuous and positive,
there exists \(\lambda_\rho>0\) such that
\(K_\rho(\bar\theta,\bar Y)\succeq\lambda_\rho I\)
uniformly in \(\bar\theta\) on the corresponding
compact region.
For the Lyapunov function \(V\) defined in the
proof of Proposition~\ref{prop:driftfree_convergence},
one has
\(\dot V=-\nabla f(\bar p_s)^\top
K_\rho(\bar\theta,\bar Y)\nabla f(\bar p_s)
\le-\lambda_\rho|\nabla f(\bar p_s)|^2\).
The uniform stability and attractivity arguments
of Proposition~\ref{prop:driftfree_convergence},
including the filter-error estimate, apply with
\(K_\phi\) replaced by \(K_\rho\).
Consequently, the complete averaged target set
\(\mathcal S^\star\) is globally uniformly
asymptotically stable, yielding
\eqref{eq:adaptive_averaged_convergence}.
This completes the proof.

Based on the stability result for the averaged adaptive system, we next
establish the corresponding practical convergence result for the original
high-frequency implementation.
\begin{theorem}
\label{thm:adaptive_residual}
Consider the original system
\eqref{eq:adaptive_closed_loop}.
Suppose Assumptions~\ref{ass:regularity}--\ref{ass:compact} hold and let conditions
\eqref{eq:shaping_function_conditions},
\eqref{eq:adaptive_factor_condition},
\eqref{eq:adaptive_gain_condition}
be satisfied.
Fix an adaptation parameter \(0<\varepsilon<1\), then for any compact
initial condition set \(\mathcal K\), any prescribed
\(\varepsilon_s>0\) and \(\varepsilon_\xi>0\), there exists
\(
\hat{\omega}^{\star}
=
\hat{\omega}^{\star}
(\varepsilon,\varepsilon_s,\varepsilon_\xi,\mathcal K)
>0
\)
such that, for all
\(\hat{\omega}\ge\hat{\omega}^{\star}\),
one has

\[
\limsup_{t\to\infty}
\left|
p_s(t)-p^\star
\right|
\le
\varepsilon_s ,
\]
and
\[
\limsup_{t\to\infty}
\left|
\xi(t)-f(p^\star)
\right|
\le
\varepsilon_\xi .
\]

\end{theorem}

\noindent\textit{Proof.}
By Proposition~\ref{prop:adaptive_convergence},
the complete averaged target set \(\mathcal S^\star\)
is globally uniformly asymptotically stable.
The periodic-coordinate stability-transfer
argument used in the proof of
Theorem~\ref{thm:driftfree_practical}
applies equally to the adaptive system,
whose vector fields remain smooth and
\(2\pi\)-periodic in the heading angle.
Applying \cite[Theorem~3]{durr2013lie}, for any compact
initial condition set \(\mathcal K\), fixed
\(0<\varepsilon<1\), and prescribed
\(\varepsilon_s,\varepsilon_\xi>0\), there exists
\(\hat\omega^\star=
\hat\omega^\star(\varepsilon,\varepsilon_s,
\varepsilon_\xi,\mathcal K)>0\)
such that, for all \(\hat\omega\ge\hat\omega^\star\),
\[
\limsup_{t\to\infty}
\operatorname{dist}(X_{\rm HF}(t),\mathcal S^\star)
\le\min\{\varepsilon_s,\varepsilon_\xi\},
\]
where \(X_{\rm HF}=(p_s,\theta,\xi)\).
As in the proof of
Theorem~\ref{thm:driftfree_practical},
the stated ultimate bounds follow from
the definition of \(\mathcal S^\star\).
The threshold also depends implicitly on
the controller parameters and the relevant
signal-field bounds.
This completes the proof.

Following the same analysis as in
Corollary~\ref{cor:driftfree_theta_limit}, the averaged heading converges to a finite limit
\(
\bar\theta(t)\to\bar\theta_\infty .
\)
Combining the convergence result in
Proposition~\ref{prop:adaptive_convergence} with the geometric relation
\eqref{eq:sensor_position}, it follows that
\(
\lim_{t\to\infty}\bar p(t)
=
p^\star-Re(\bar\theta_\infty).
\)
\begin{remark}
\label{rem:adaptive_terminal_envelope}
The adaptive probing design attenuates the
leading-order oscillatory corrections in the
Lie-bracket approximation. Since
\(\rho_\varepsilon(0)=\varepsilon\), the direct
probing envelope near the source scales as
\(O(\varepsilon\hat\omega^{-1/2})\), compared
with \(O(\hat\omega^{-1/2})\) for the fixed-gain
design. Moreover, the matched feedback satisfies
\(\phi(Y)/\rho_\varepsilon(Y)=O(Y)\) as
\(Y\to0\), so the sine-channel contributions
also vanish near the source. This attenuation
reduces the leading-order local probing
oscillations, while the complete finite-frequency
residual is also influenced by higher-order
averaging terms and the coupled measurement-filter
dynamics. In practical implementation, decreasing
\(\varepsilon\) also reduces the local averaged
correction gain, since
\(\Gamma_\rho(0)=\kappa_\rho\varepsilon\),
and may slow convergence. The frequency threshold in
Theorem~\ref{thm:adaptive_residual}
may also depend on \(\varepsilon\).
Therefore, the selection of \(\varepsilon\) should
balance probing attenuation, convergence performance,
and practical frequency requirements.
\end{remark}

The adaptive mechanism provides an
additional means of residual reduction through the joint adjustment of
\(\varepsilon\) and \(\hat{\omega}\). In particular, for a fixed finite
frequency, decreasing \(\varepsilon\) reduces the leading
local probing envelope near the source, as discussed in
Remark~\ref{rem:adaptive_terminal_envelope}. This provides an additional
finite-frequency tuning mechanism beyond increasing \(\hat\omega\), and the
effect is illustrated numerically in Fig.~\ref{fig:adaptive_epsilon}.
\section{Adaptive Tracking of Slowly Moving Sources}
The preceding analysis focuses on static sources. In some practical
applications, however, the source location may exhibit slow temporal
variations, as encountered in environmental monitoring, chemical plume
localization, and mobile signal field tracking.
In this section, we consider the adaptive dual-channel system for slowly moving
sources. The control law remains unchanged from the adaptive high-frequency
system defined in \eqref{eq:adaptive_closed_loop}, while the measured field
becomes time-varying due to the source motion.

\begin{assumption}
\label{ass:moving_source}
There exists a time-independent profile function
\(F:\mathbb R^2\to\mathbb R\)
and a source trajectory
\(p^\star\in C^3([0,\infty);\mathbb R^2)\)
such that
\(
f(p,t)=F(p-p^\star(t)).
\)
The profile \(F\) satisfies Assumptions~\ref{ass:regularity}--\ref{ass:compact}
with the source point located at the origin.
Moreover, the source velocity and acceleration
satisfy
\(
|\dot p^\star(t)|\le\nu,
|\ddot p^\star(t)|\le a_{\max},
\forall t\ge0,
\)
for finite constants \(\nu,a_{\max}>0\).
\end{assumption}

Under Assumption~\ref{ass:moving_source}, the time-independent profile
\(F\) satisfies Assumptions~\ref{ass:regularity}--\ref{ass:compact}
with the source point located at the origin. Hence, for each fixed \(t\),
the moving signal field \(f(\cdot,t)\) has a unique source point at
\(p^\star(t)\), and the required regularity and compactness properties
are inherited from \(F\) in the moving error coordinates.
With \(q=p_s-p^\star(t)\) and \(Y=F(q)-\xi\),
the original sensor dynamics satisfy
\(\dot q=ve(\theta)+Ru_\theta e_\perp(\theta)
-\dot p^\star(t)\).
Lie-bracket averaging then yields
\(\dot{\bar q}
=K_\rho(\bar\theta,\bar Y)\nabla F(\bar q)
-\dot p^\star(t)\), where
\(\bar q=\bar p_s-p^\star(t)\) and
\(\bar Y=F(\bar q)-\bar\xi\).
The source velocity remains as an additive drift,
while the translation structure of \(F\),
together with the bounds on
\(\dot p^\star\) and \(\ddot p^\star\),
ensures time-uniform derivative bounds
on compact sets in the moving error coordinates,
independently of the absolute source position.
The following result establishes the corresponding tracking bound
for the adaptive averaged system.

\begin{proposition}
\label{prop:adaptive_tracking}
Consider the averaged system
\eqref{eq:adaptive_lb} under the moving-source model.
Suppose
Assumption~\ref{ass:moving_source} holds, and let conditions
\eqref{eq:shaping_function_conditions},
\eqref{eq:adaptive_factor_condition},
\eqref{eq:adaptive_gain_condition}
be satisfied.
Then, for any compact initial condition set
\(\mathcal K\) in the
moving error coordinates \((\bar q,\bar\theta,\bar\xi)\)
and any prescribed
tracking radius \(r>0\), there exists an admissible source velocity bound
\(
\bar\nu(r,\mathcal K)>0
\)
such that, if
\begin{equation}
|\dot p^\star(t)|\le \nu<\bar\nu(r,\mathcal K),
\label{eq:moving_source_velocity_bound}
\end{equation}
one has
\begin{equation}
\limsup_{t\to\infty}
|\bar p_s(t)-p^\star(t)|
\leq r .
\label{eq:adaptive_tracking_bound}
\end{equation}
Moreover, the averaged system admits a compact,
uniformly asymptotically stable tracking set
within the prescribed radius \(r\), which
uniformly attracts \(\mathcal K\).
\end{proposition}

\noindent\textit{Proof.}
Recall the averaged tracking error
\begin{equation}
\bar q(t):=\bar p_s(t)-p^\star(t).
\label{eq:moving_tracking_error}
\end{equation}
Its dynamics are given by
\(\dot{\bar q}
=K_\rho(\bar\theta,\bar Y)\nabla F(\bar q)
-\dot p^\star(t)\).
Consider the Lyapunov function
\(
V(\bar q)=F(0)-F(\bar q).
\)
Since \(F\) attains its unique maximum at \(\bar q=0\), the function
\(V(\bar q)=F(0)-F(\bar q)\) is positive definite with respect to the origin.
Differentiating \(V\) along the averaged tracking dynamics gives
\[
\dot V
=
-\nabla F(\bar q)^\top
K_\rho(\bar\theta,\bar Y)
\nabla F(\bar q)
+
\nabla F(\bar q)^\top \dot p^\star(t).
\]

We first construct a compact region in the moving error coordinate. Let
\(\mathcal K_{\bar q}\) and \(\mathcal K_\xi\) denote the projections of the initial
condition set \(\mathcal K\) onto the \(\bar q\)- and \(\bar\xi\)-coordinates,
respectively. Since \(\mathcal K_{\bar q}\) is compact and \(F\) is continuous,
\(\min_{\bar q\in\mathcal K_{\bar q}}F(\bar q)\) is well defined.
Choose a constant \(c_K\in F(\mathbb R^2)\) such that
\(c_K<\min_{\bar q\in\mathcal K_{\bar q}}F(\bar q)\)
and \(c_K<F(0)\), and define
\(\mathcal S_K:=\{\bar q\in\mathbb R^2:\ F(\bar q)\ge c_K\}\).
By Assumption~\ref{ass:moving_source}, the profile \(F\) satisfies the
compact superlevel-set condition in the moving error coordinate. Hence
\(\mathcal S_K\) is compact and contains all initial tracking errors in its
interior.
When \(\bar q(t)\in\mathcal S_K\), one has
\(F(\bar q(t))\in[c_K,F(0)]\). From
\eqref{eq:washout}, the filter state \(\bar\xi(t)\) remains in the compact
interval
\(I_{\xi,K}:=[\min\{\inf \mathcal K_\xi,c_K\},
\max\{\sup \mathcal K_\xi,F(0)\}]\)
as long as \(\bar q(t)\in\mathcal S_K\).
Therefore, on the compact set
\(\mathcal Z_K:=\mathcal S_K\times\mathbb S^1\times I_{\xi,K}\), the gain
condition \eqref{eq:adaptive_gain_condition}, together with \(k_v>0\) and
\(k_\theta>0\), implies that there exists \(\lambda_K>0\) such that
\[
\nabla F(\bar q)^\top
K_\rho(\bar\theta,\bar Y)\nabla F(\bar q)
\ge
\lambda_K|\nabla F(\bar q)|^2,
\quad
(\bar q,\bar\theta,\bar\xi)\in\mathcal Z_K .
\]
Using \eqref{eq:moving_source_velocity_bound}, we obtain, as long as
\(\bar q(t)\in\mathcal S_K\),
\[
\dot V
\le
-\lambda_K|\nabla F(\bar q)|^2
+
|\nabla F(\bar q)|\,\nu .
\]
We now prove that \(\mathcal S_K\) is forward invariant for sufficiently small
source velocity. Since \(\partial\mathcal S_K\) is compact and does not
contain the origin, and since \(\nabla F(\bar q)=0\) only at \(\bar q=0\),
there exists \(m_K>0\) such that
\(|\nabla F(\bar q)|\ge m_K\) for all
\(\bar q\in\partial\mathcal S_K\).
Therefore, on \(\partial\mathcal S_K\),
\(\dot V\le-|\nabla F(\bar q)|(\lambda_Km_K-\nu)\).
Hence, if \(\nu<\lambda_Km_K\), then
\(\dot V<0\) on \(\partial\mathcal S_K\).
Since
\(\mathcal S_K=\{\bar q:\ V(\bar q)\le F(0)-c_K\}\),
the trajectory cannot leave
\(\mathcal S_K\). Thus
\(\bar q(t)\in\mathcal S_K\) for all \(t\ge t_0\).

Next, define
\(\mathcal S_{K,r}:=\{\bar q\in\mathcal S_K:\ |\bar q|\ge r\}\).
If \(\mathcal S_{K,r}\neq\emptyset\), let
\(\alpha_r:=\min_{\bar q\in\mathcal S_{K,r}}V(\bar q)>0\);
otherwise, set \(\alpha_r:=F(0)-c_K\).
Choose \(0<c_r<\min\{\alpha_r,F(0)-c_K\}\)
and define
\(\Omega_{c_r}:=\{\bar q\in\mathcal S_K:\ V(\bar q)\le c_r\}\).
By construction,
\begin{equation}
\Omega_{c_r}\subset\{\bar q:\ |\bar q|<r\}.
\label{eq:adaptive_sublevel_radius}
\end{equation}
Now define
\(\mathcal Q_{c_r}:=\{\bar q\in\mathcal S_K:\ V(\bar q)\ge c_r\}\).
Since \(V(0)=0<c_r\), the origin does not belong to
\(\mathcal Q_{c_r}\). Moreover, \(\mathcal Q_{c_r}\) is compact.
By Assumption~\ref{ass:moving_source},
\(\nabla F(\bar q)=0\) only at \(\bar q=0\).
Therefore, there exists \(m_{c_r}>0\)
such that \(|\nabla F(\bar q)|\ge m_{c_r}\) for all
\(\bar q\in\mathcal Q_{c_r}\).
For \(\bar q\in\mathcal Q_{c_r}\), we obtain
\(\dot V\le-|\nabla F(\bar q)|(\lambda_Km_{c_r}-\nu)\).
Choose
\[
\bar\nu(r,\mathcal K)
:=\lambda_K\min\{m_K,m_{c_r}\}.
\]
Then, for every
\(\nu<\bar\nu(r,\mathcal K)\), there exists
\[
\sigma_r
:=m_{c_r}(\lambda_Km_{c_r}-\nu)>0
\]
such that
\(\dot V\le-\sigma_r<0\) for all
\(\bar q\in\mathcal Q_{c_r}\).

Since \(\dot V\le-\sigma_r\) whenever
\(V(\bar q)\ge c_r\), every trajectory starting
in \(\mathcal K\) enters \(\Omega_{c_r}\)
within a uniform time satisfying
\[
T_r-t_0\le
\frac{
\max\{0,\max_{\bar q\in\mathcal K_{\bar q}}V(\bar q)-c_r\}
}{\sigma_r}.
\]
Since \(\dot V<0\) on \(V=c_r\),
the set \(\Omega_{c_r}\) is forward invariant.
Together with the uniform entry estimate and
\eqref{eq:adaptive_sublevel_radius}, this yields
\[
\limsup_{t\to\infty}
|\bar p_s(t)-p^\star(t)|\le r.
\]
Finally, consider the complete tracking set
\(\mathcal T_{K,r}:=\Omega_{c_r}\times
\mathbb S^1\times I_{\xi,K}\).
To establish its uniform Lyapunov stability,
consider a slightly enlarged sublevel set
\(\{ \bar q:V(\bar q)\le c_r+\delta_V\}\)
and a \(\delta_\xi\)-neighborhood of
\(I_{\xi,K}\).
Since \(\dot V\le-\sigma_r<0\) on
\(V=c_r\), uniformly over
\(\mathbb S^1\times I_{\xi,K}\),
continuity and compactness ensure that,
for sufficiently small
\(\delta_V,\delta_\xi>0\),
\(\dot V<0\) also holds on the enlarged
boundary \(V=c_r+\delta_V\).
The enlarged sublevel set can be chosen
within \(\mathcal S_K\), so that
\(F(\bar q)\in I_{\xi,K}\).
The explicit solution of the filter dynamics
then shows that the distance of
\(\bar\xi(t)\) to \(I_{\xi,K}\)
does not increase and decays exponentially.
Consequently, the enlarged product set
is forward invariant and can be chosen
arbitrarily close to \(\mathcal T_{K,r}\),
establishing uniform Lyapunov stability.
Furthermore, the strict decrease of
\(V\) outside \(\Omega_{c_r}\)
provides a uniform finite-time entry
estimate also for initial conditions
in a sufficiently small neighborhood
of \(\mathcal T_{K,r}\).
Together with the exponential convergence
of the filter state toward \(I_{\xi,K}\),
this establishes uniform local attractivity.
Combined with uniform Lyapunov stability,
it follows that \(\mathcal T_{K,r}\)
is uniformly asymptotically stable
and uniformly attracts \(\mathcal K\).
This completes the proof.

We next
derive the corresponding tracking statement for the original high-frequency
implementation.
\begin{theorem}
\label{thm:moving_practical}
Consider the original
system
\eqref{eq:adaptive_closed_loop}
under the moving-source model.
Suppose
Assumption~\ref{ass:moving_source} holds, and let conditions
\eqref{eq:shaping_function_conditions},
\eqref{eq:adaptive_factor_condition},
\eqref{eq:adaptive_gain_condition} be satisfied.
Let \(\mathcal K\) be a compact set of initial conditions and
\(r_{\mathrm{tr}}>0\) be prescribed. Suppose
\eqref{eq:moving_source_velocity_bound} holds with
\(r=r_{\mathrm{tr}}/2\) and \(\mathcal K\). Fix an adaptation parameter  \(0<\varepsilon<1\). Then there exists
\(
\hat{\omega}^\star
=
\hat{\omega}^\star
(\varepsilon,\nu,r_{\mathrm{tr}},\mathcal K)>0
\)
such that, for all \(\hat{\omega}\ge\hat{\omega}^\star\), every solution of
the original high-frequency system initialized in \(\mathcal K\) satisfies
\begin{equation}
\limsup_{t\to\infty}
|p_s(t)-p^\star(t)|
\le
r_{\mathrm{tr}} .
\label{eq:moving_original_tracking_bound}
\end{equation}
\end{theorem}

\noindent\textit{Proof.}
Fix a compact initial set \(\mathcal K\), a tracking
radius \(r_{\mathrm{tr}}>0\), and \(0<\varepsilon<1\).
Set \(r_0=r_{\mathrm{tr}}/2\).
By Proposition~\ref{prop:adaptive_tracking},
the averaged error system admits a compact,
uniformly asymptotically stable tracking set
\(\mathcal T_{K,r_0}\) that uniformly attracts
\(\mathcal K\) and satisfies
\(\mathcal T_{K,r_0}\subset
\{(\bar q,\bar\theta,\bar\xi):|\bar q|<r_0\}\).
Choose \(0<\eta<r_{\mathrm{tr}}/2\).
Using the local practical stability-transfer
argument of \cite[Theorem~2]{durr2013lie}
in the periodic heading coordinates,
there exist
\(\delta>0\) and \(\hat\omega_1>0\) such that,
for all \(\hat\omega\ge\hat\omega_1\),
every original trajectory initialized within
the \(\delta\)-neighborhood of
\(\mathcal T_{K,r_0}\) remains within its
\(\eta\)-neighborhood thereafter.
Since \(\mathcal T_{K,r_0}\) uniformly attracts
\(\mathcal K\), there exists \(T_K>0\)
such that every averaged trajectory starting
in \(\mathcal K\) enters the
\(\delta/2\)-neighborhood of
\(\mathcal T_{K,r_0}\) by \(t_0+T_K\).
In the moving error coordinates, the source
motion enters only through the bounded
time-varying drift \(-\dot p^\star(t)\).
The derivative bounds established above,
together with the periodic probing inputs,
allow the finite-time Lie-bracket
approximation \cite[Theorem~1]{durr2013lie}
to be applied uniformly in the initial time.
Thus, for sufficiently large
\(\hat\omega\ge\hat\omega_2\),
the original and averaged error trajectories
starting from the same initial state satisfy
\[
|z(t_0+T_K)-\bar z(t_0+T_K)|<\delta/2,
\]
where \(z=(q,\theta,\xi)\) and
\(\bar z=(\bar q,\bar\theta,\bar\xi)\).
Consequently,
\[
\operatorname{dist}
\bigl(z(t_0+T_K),\mathcal T_{K,r_0}\bigr)
<\delta.
\]
Taking
\(\hat\omega^\star=\max\{\hat\omega_1,
\hat\omega_2\}\), the local practical
stability estimate applies from
\(t_0+T_K\) onward. Since every point of
\(\mathcal T_{K,r_0}\) satisfies
\(|\bar q|<r_0\), it follows that
\[
\limsup_{t\to\infty}
|p_s(t)-p^\star(t)|
\le r_0+\eta<r_{\mathrm{tr}}.
\]
This completes the proof.

Theorem~\ref{thm:moving_practical} establishes practical tracking of the
moving source, rather than exact asymptotic tracking. The size of the final
tracking neighborhood reflects the combined influence of the source motion,
the residual adaptive probing level, and the finite-frequency implementation.
It is worth noting that the stability of the system relies only
on the compact-set positive definiteness of \(K_\rho\), and hence also applies
to the fixed-gain drift-free matrix \(K_\phi\). The role of adaptive probing is
reflected in the original finite-frequency system, where the local
probing-envelope reduction in Remark~\ref{rem:adaptive_terminal_envelope} can
lead to a smaller practical tracking bound.
\begin{remark}
\label{rem:moving_vehicle_center}
The moving-source tracking result is stated in terms of the sensor position
\(p_s\). By the sensor offset relation \eqref{eq:sensor_position} and the
tracking estimate \eqref{eq:moving_original_tracking_bound}, the mobile body
center satisfies
\[
\begin{aligned}
\limsup_{t\to\infty}
|p(t)-p^\star(t)|
&\le
\limsup_{t\to\infty}
|p_s(t)-p^\star(t)|
+
R
\\
&\le
r_{\mathrm{tr}}+R .
\end{aligned}
\]
Therefore, the mobile body center remains in an
\((r_{\mathrm{tr}}+R)\)-neighborhood of the moving source in the practical
tracking sense. Unlike the static-source case, no fixed heading limit is
asserted here, since the motion of \(p^\star(t)\) may continuously excite the
heading dynamics.
\end{remark}
\section{Simulation Results}
Unless otherwise specified in the corresponding figure caption, all
simulation parameters and the source field follow the common setup below.
The common parameters are
\(R=1\), \(h=1.2\), \(\omega_v=90\), and \(\omega_\theta=100\), where
\(R\) denotes the sensor offset in \eqref{eq:sensor_position}, \(h\)
denotes the washout-filter coefficient in \eqref{eq:washout}, and
\(\omega_v,\omega_\theta\) denote the translational and steering perturbation
frequencies in the unified dual-channel implementation
\eqref{eq:general_dual_channel}.
For illustrative purposes, the scalar source field is selected as
\[
f(p_s)
=
\exp\left(
-\frac{|p_s-p^\star|^2}{2\sigma^2}
\right)
\]
with \(p^\star=(0,0)^\top\) and \(\sigma=7\).
Unless otherwise specified, the simulations were performed
in MATLAB using the variable-step solver \texttt{ode45},
with relative and absolute tolerances of \(10^{-7}\)
and \(10^{-9}\), respectively, and a maximum integration step size of \(0.02\).

\subsection{From Persistent Drift to Drift-Free Source Seeking}
\begin{figure}[t]
    \centering
    \includegraphics[width=\linewidth]
    {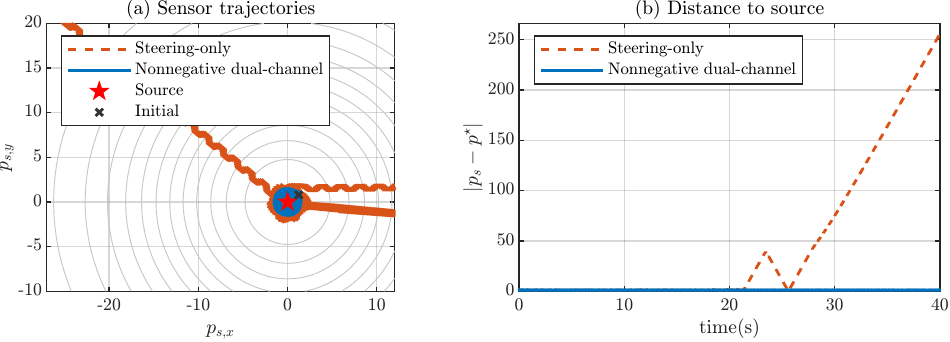}

    \caption{\small
    Matched comparison of steering-only and
    nonnegative-speed dual-channel designs.
    Common parameters:
    \(R=1\), \(\sigma=12\), \(h=20\),
    \(v_0=20\), \(\omega_\theta=700\),
    \(a_\theta=c_\theta=14\),
    \(\phi(Y)=0.25\tanh(320Y)\), and
    \(x(0)=[0.25,0.80,0,0.992382]^\top\).
    The dual-channel design uses
    \(\omega_v=600\), \(a_v=0.367056\),
    and \(c_v=1.468224\), whereas the
    steering-only design sets \(a_v=c_v=0\).
    Results are shown over \(0\)--\(40\) s.
    (a) Sensor trajectories.
    (b) Distance to the source.
    }

    \label{fig:X1_classical_nonnegative}
\end{figure}

\begin{figure}[t]
    \centering
    \includegraphics[width=0.82\linewidth]{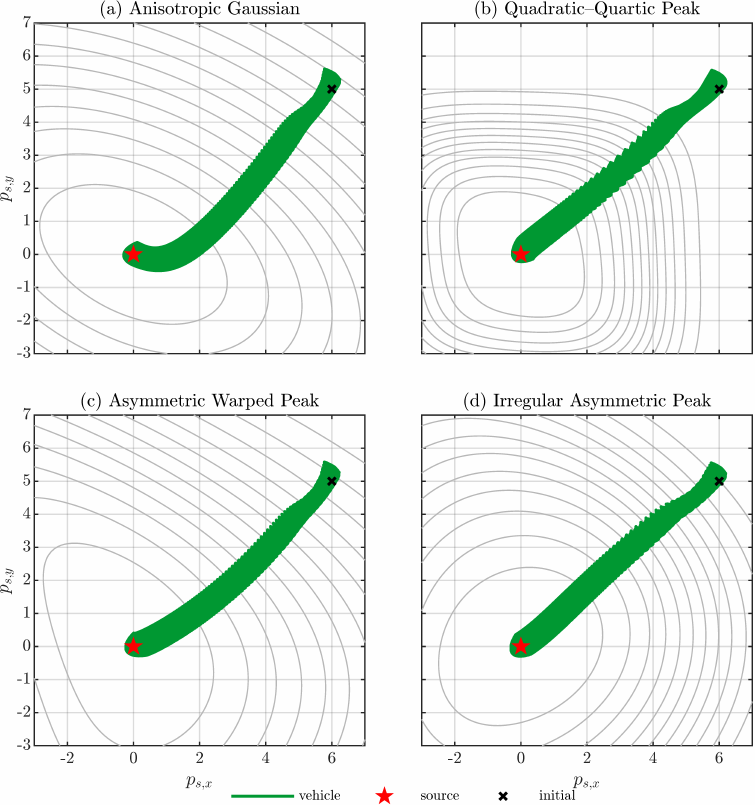}
    \caption{\small Drift-free source seeking under four challenging signal fields. Initial condition: \(x(0)=[5,5,0,0]^\top\). Parameters: \(a_v=c_v=a_\theta=c_\theta=2\). The trajectories show consistent source-seeking behavior under non-circular,
anisotropic, rotated, nonquadratic, coupled, and genuinely asymmetric level
sets.}
    \label{fig:X3_challenging_fields}
\end{figure}

Fig.~\ref{fig:X1_classical_nonnegative} presents a matched
ablation of the translational excitation channel.
The steering-only counterpart is obtained by setting
\(a_v=c_v=0\), while keeping the nominal forward speed,
steering excitation, measurement-feedback function,
signal field, and initial conditions unchanged.
As shown in Fig.~\ref{fig:X1_classical_nonnegative},
the steering-only design exhibits pronounced drift,
whereas the nonnegative-speed dual-channel design
maintains a bounded residual orbit.
The corresponding reduced averaged equilibria
have maximum Jacobian eigenvalue real parts of
\(0.069444\) and \(-0.005051\), respectively,
indicating that the added translational excitation
stabilizes the selected equilibrium.
In the extended \(100\)-s simulation,
the dual-channel design achieves a mean
sensor-source distance of \(1.165926\)
over the final \(20\) s, closely matching
the averaged orbit radius \(r_\star=1.168907\).
\begin{figure}[t]
    \centering
    \includegraphics[width=\linewidth]
    {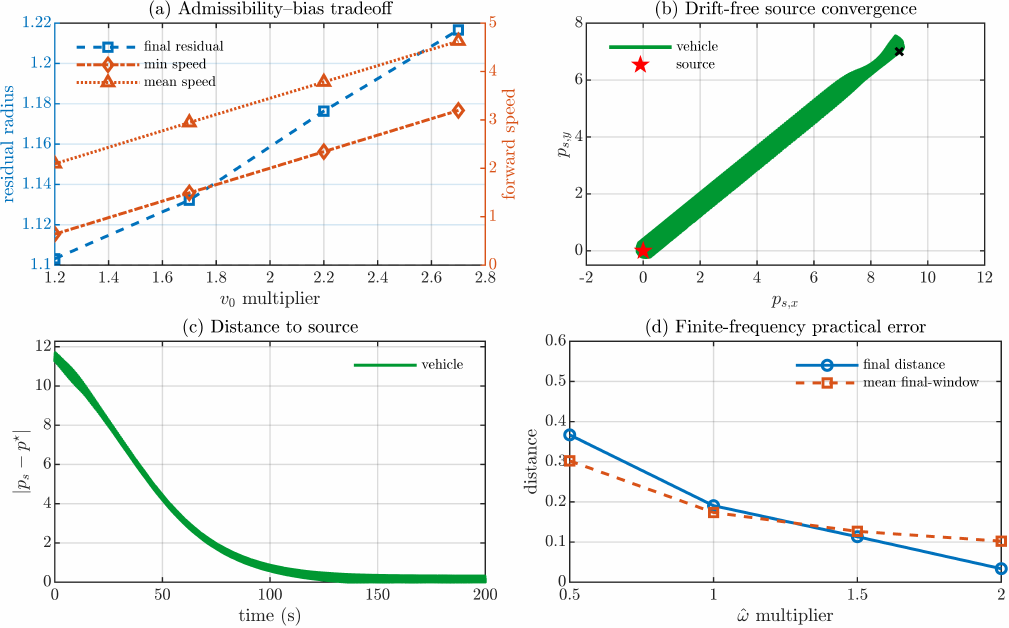}
    \caption{\small
    Admissibility--bias tradeoff and drift-free source seeking.
    Initial condition: \(x(0)=[8,7,0,0]^\top\).
    (a) Nonnegative-speed design with
    \(a_v=c_v=0.08\), \(a_\theta=c_\theta=7.5\),
    and \(\phi(Y)=0.25\tanh(80Y)\), and
    \(v_0=0.1\sqrt{\omega_v}+0.001\).
    (b)--(d) Drift-free design with
    \(a_v=c_v=a_\theta=c_\theta=2\)
    and \(\phi(Y)=Y\).
    }
    \label{fig:X2_bias_driftfree_frequency}
\end{figure}
Fig.~\ref{fig:X2_bias_driftfree_frequency}(a) verifies the
admissibility--bias tradeoff predicted in
Section~\ref{sec:nonnegative}. Increasing the positive
offset \(v_0\) improves the nonnegative-speed margin but enlarges the
residual orbit, consistent with the theoretical residual-bias relation. In
Figs.~\ref{fig:X2_bias_driftfree_frequency}(b) and (c), the drift-free
bidirectional design produces trajectories that evolve smoothly along the
gradient direction toward the source, eliminating persistent forward-motion
drift. Fig.~\ref{fig:X2_bias_driftfree_frequency}(d) shows that increasing
the frequency-scaling parameter \(\hat{\omega}\) reduces the finite-frequency
residual error.
\begin{table}[t]
\centering
\refstepcounter{table}
{\small
\noindent Table~\thetable. Mean sensor-source distance
in comparisons with representative source-seeking methods.
\par}
\vspace{4pt}

\small
\setlength{\tabcolsep}{6pt}
\renewcommand{\arraystretch}{1.15}
\begin{tabular}{@{}llc@{}}
\hline
Design & Method & Mean distance \\
\hline
Nonnegative & Proposed dual-channel & 1.1659 \\
            & Ref.~\cite{cochran2009nonholonomic} & 1.0898 \\
\hline
Drift-free  & Proposed dual-channel & 0.1606 \\
            & Ref.~\cite{zhang2007source} & 1.0013 \\
\hline
\end{tabular}
\label{tab:published_comparison}
\end{table}
Table~\ref{tab:published_comparison} compares the proposed designs
with two representative nonholonomic source-seeking methods
\cite{zhang2007source,cochran2009nonholonomic}
under matched settings.
While \cite{cochran2009nonholonomic} achieves a slightly smaller
residual distance, our nonnegative-speed design introduces
a distinct stabilization mechanism through longitudinal
Lie-bracket correction.
For the drift-free case, our design achieves better
sensor localization than \cite{zhang2007source},
which instead provides better vehicle-center localization,
reflecting different control objectives.
Furthermore, our drift-free analysis extends beyond radial
fields to general smooth signal fields, including the
nonradial and asymmetric cases in
Fig.~\ref{fig:X3_challenging_fields}.

Fig.~\ref{fig:X3_challenging_fields} evaluates the drift-free design under
four representative source fields of the form
\[
f_i(p_s)=\exp\bigl(-V_i(p_s-p^\star)\bigr),
\qquad i=1,\ldots,4,
\]
where \(q:=p_s-p^\star\). The first two fields are nonradial but still
center-symmetric, while the last two fields are genuinely asymmetric. More
specifically,
\[
\begin{aligned}
V_1(q)
&=
\frac{1}{2}q^\top A_1q,
\\
V_2(q)
&=
\frac{1}{2}q^\top A_2q
+
0.0025q_1^4
+
0.0040q_2^4,
\\
V_3(q)
&=
\frac{1}{2}z_3(q)^\top A_3z_3(q),
\\
V_4(q)
&=
\frac{1}{2}z_4(q)^\top A_4z_4(q)
\\
&\quad+
0.00045
\bigl(z_{4,1}^2(q)+0.55z_{4,2}^2(q)\bigr)^2,
\end{aligned}
\]
where
\(z_3(q):=[q_1+0.08q_2^2,\ q_2]^\top\) and
\(z_4(q):=[q_1+0.040q_2^2+0.0008q_2^3,\ q_2]^\top\).
The matrices are given by
\[
\begin{aligned}
A_1
&=
\sigma^{-2}
\begin{bmatrix}
1.0 & 0.55\\
0.55 & 1.8
\end{bmatrix},
\qquad
A_2
=
\sigma^{-2}
\begin{bmatrix}
1.4 & 0.45\\
0.45 & 0.9
\end{bmatrix},
\\
A_3
&=
\sigma^{-2}
\begin{bmatrix}
1.4 & 0.45\\
0.45 & 0.9
\end{bmatrix},
\qquad
A_4
=
\sigma^{-2}
\begin{bmatrix}
1.05 & -0.28\\
-0.28 & 1.35
\end{bmatrix}.
\end{aligned}
\]
All four fields use the same width parameter \(\sigma=7\). These fields cover non-circular, anisotropic, rotated, coupled, and genuinely
asymmetric level sets, and the drift-free design maintains consistent
source-seeking performance across all tested field geometries.

\subsection{Nonlinear Output Shaping in Drift-Free Dynamics}

\begin{figure}[t]
    \centering
    \includegraphics[width=\columnwidth]{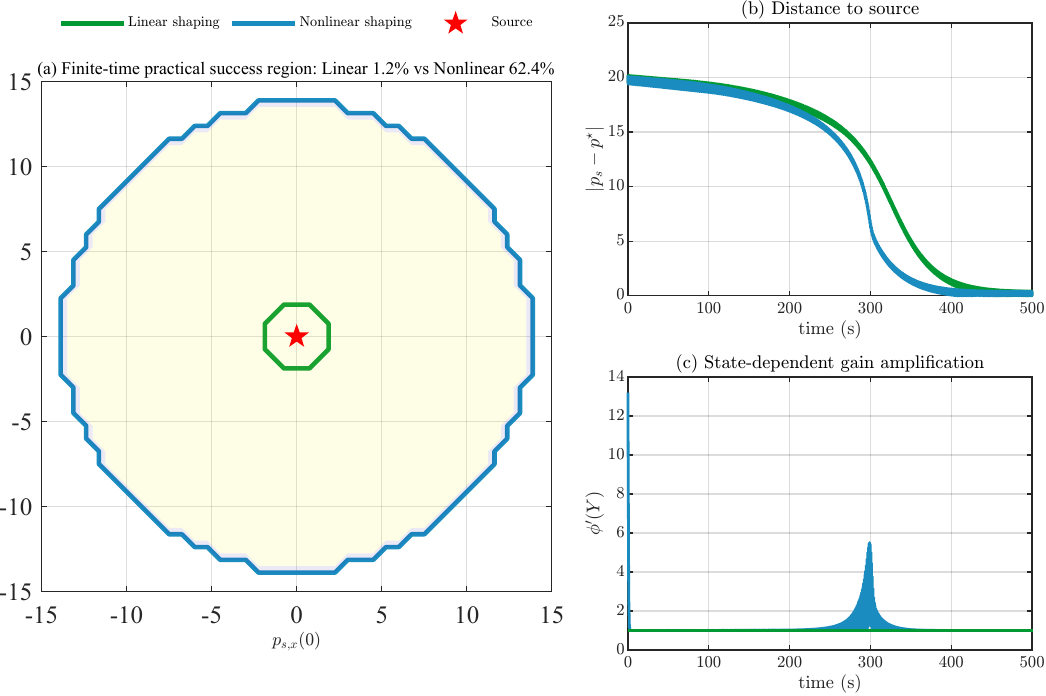}
    \caption{\small
    Effect of nonlinear output shaping in the drift-free dual-channel design.
    Linear shaping: $\phi(Y)=Y$.
    Nonlinear shaping:
    $\phi(Y)=Y+\gamma_s(\eta_sY)^3/(1+(\eta_sY)^2)$.
    Parameters:
    $a_v=c_v=a_\theta=c_\theta=2$,
    $\eta_s=5$, $\gamma_s=5$.
    (a) Finite-time practical success
    regions over
    $p_s(0)\in[-15,15]\times[-15,15]$ with
    $\theta(0)=55^\circ$, $\xi(0)=0$, $T=13$,
    and success criterion
    $|\bar p_s(T)-p^\star|\le1.1$.
    (b) Representative distance-to-source evolution from $x(0)=[12,15,0,0.1]^\top$.
    (c) Gain modulation effect through $\phi'(Y)$.
    }
    \label{fig:x4_nonlinear_shaping}
\end{figure}

Fig.~\ref{fig:x4_nonlinear_shaping} compares linear and nonlinear output shaping within the drift-free dual-channel framework under identical control parameters.
The results in Fig.~\ref{fig:x4_nonlinear_shaping}(a) show the finite-time success regions over a grid of initial conditions. Compared with the linear case, the nonlinear shaping expands the set of initial states that reach a neighborhood of the source within the prescribed time horizon, indicating improved transient performance.

Fig.~\ref{fig:x4_nonlinear_shaping}(b) presents a representative trajectory. Both designs preserve convergence toward the source, while the nonlinear shaping exhibits a faster reduction in the distance during the transient phase.
Fig.~\ref{fig:x4_nonlinear_shaping}(c) illustrates the evolution of $\phi'(Y)$. When the filtered mismatch is large, the nonlinear shaping increases the effective gain in the correction channel, leading to stronger transient response. As the mismatch decreases, $\phi'(Y)$ smoothly returns toward its nominal level, and the dynamics gradually recover the linear regime.
Overall, the nonlinear shaping improves transient convergence behavior by state-dependent modulation of the effective gain, while preserving the structure of the drift-free averaged dynamics.
\subsection{Adaptive Probing for Static Sources}

\begin{figure*}[t]
\centering
\hspace*{-7mm}
\includegraphics[width=0.98\textwidth]{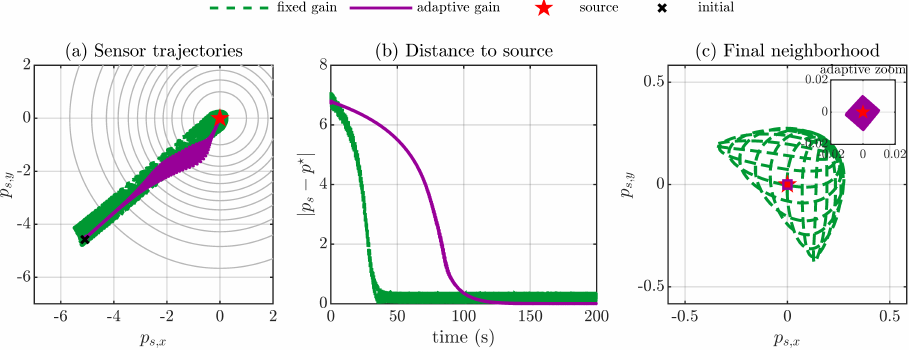}
\caption{\small
Static source localization: fixed gain vs adaptive probing. Initial condition:
$x(0)=[-6,-5,25^\circ,0]^\top$.
The adaptive design uses $\varepsilon=0.035$, $\delta_\rho=0.01$, and
$\kappa_\rho=8.0$, which ensure $\Gamma_\rho(Y)>0$.
(a) Sensor trajectories under fixed and adaptive probing.
(b) Distance evolution $|p_s-p^\star|$ over time.
(c) Final neighborhood comparison showing reduced steady-state oscillation under adaptive probing.
}
\label{fig:adaptive_static}
\end{figure*}

Fig.~\ref{fig:adaptive_static} reports the performance of adaptive probing for static source localization under the drift-free dual-channel framework, compared with the fixed-gain design under identical initial conditions.
In the simulations,
\(\rho_\varepsilon(Y)=\varepsilon+(1-\varepsilon)
(\sqrt{Y^2+\delta_\rho^2}-\delta_\rho)/
(1+\sqrt{Y^2+\delta_\rho^2}-\delta_\rho)\), and the paired
measurement feedback is selected as
\(\phi(Y)=\rho_\varepsilon^2(Y)
\int_0^Y \kappa_\rho/\rho_\varepsilon(s)\,ds\), which gives
\(\Gamma_\rho(Y)=\kappa_\rho\rho_\varepsilon(Y)>0\).
As shown in Fig.~\ref{fig:adaptive_static}(a), both methods steer the sensor toward the source region, while the adaptive strategy produces a more concentrated terminal behavior. Fig.~\ref{fig:adaptive_static}(b) indicates that both approaches achieve convergence, whereas adaptive probing yields a lower residual level in the steady state. Fig.~\ref{fig:adaptive_static}(c) further highlights the final neighborhood behavior, where adaptive probing reduces the amplitude of terminal oscillations.

\begin{figure}[t]
\centering
\includegraphics[width=\linewidth]{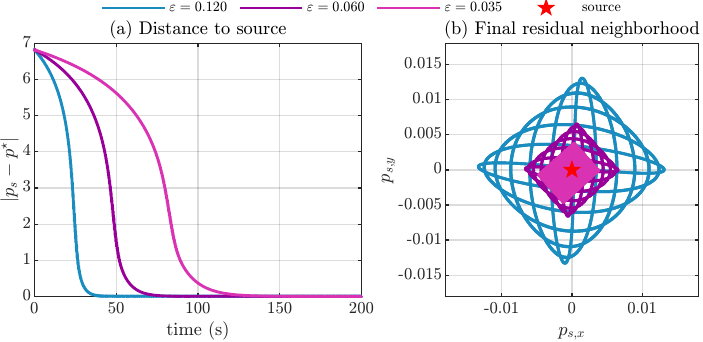}
\caption{\small
Effect of the adaptive parameter \(\varepsilon\)
under identical perturbation frequencies
\(\omega_v=600\) and \(\omega_\theta=700\).
Initial condition:
\(x(0)=[-6,-5,25^\circ,0]^\top\).
The adaptive law uses \(\rho_\varepsilon(Y)\)
with \(\delta_\rho=0.01\), \(\kappa_\rho=8.0\),
and \(\varepsilon=0.12\), \(0.06\), and \(0.035\).
(a) Distance evolution \(|p_s-p^\star|\) over time.
(b) Zoomed terminal trajectories near the source
showing the residual neighborhood for different
\(\varepsilon\).
}
\label{fig:adaptive_epsilon}
\end{figure}

Fig.~\ref{fig:adaptive_epsilon} further illustrates the influence of the
adaptation parameter \(\varepsilon\) by comparing several implementations
under identical initial conditions, perturbation frequencies, and signal
field. Fig.~\ref{fig:adaptive_epsilon}(a) shows that all cases approach the
source, while Fig.~\ref{fig:adaptive_epsilon}(b) provides a magnified view of
the terminal trajectories near the source. The terminal residual neighborhood
varies with \(\varepsilon\), confirming its role in regulating the
finite-frequency residual behavior. Overall, adaptive probing provides an
effective way to regulate the residual neighborhood while preserving the
drift-free dual-channel structure.
Over the terminal interval \(t\in[160,200]\),
the RMS sensor-source distance decreases from
\(0.080068\) under fixed-gain probing to
\(0.009444\), \(0.004721\), and \(0.002827\)
under adaptive probing with
\(\varepsilon=0.12\), \(0.06\), and \(0.035\),
respectively, demonstrating substantial
finite-frequency residual attenuation.

\subsection{Adaptive Tracking of Slowly Moving Sources}

\begin{figure*}[t]
\centering
\includegraphics[width=0.98\textwidth]{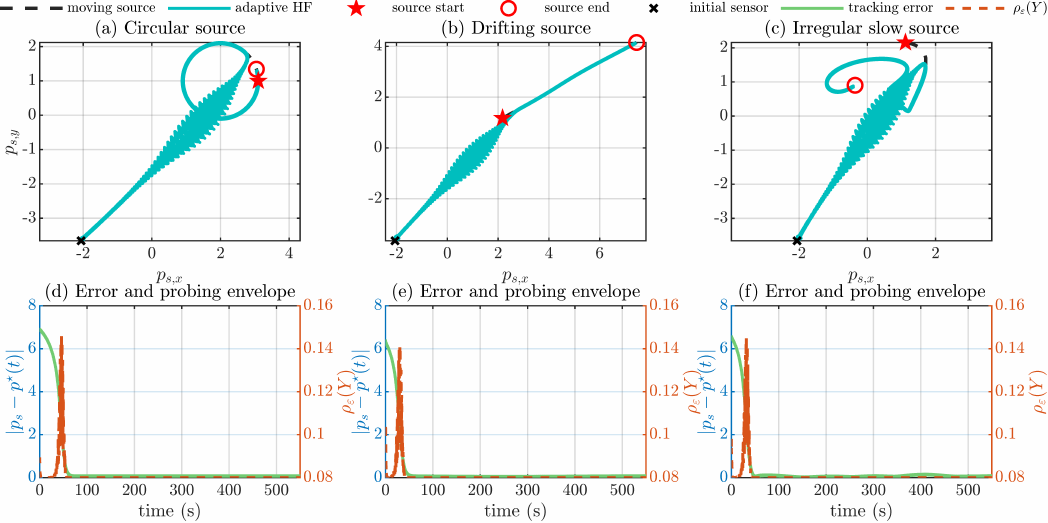}
\caption{\small
Adaptive tracking of slowly moving sources under the drift-free dual-channel framework. Initial condition:
$x(0)=[-3,-4,20^\circ,0]^\top$.
Control parameters:
$a_v=c_v=a_\theta=c_\theta=2$.
Adaptive probing parameters:
$\rho_\varepsilon(Y)$ with $\varepsilon=0.08$, $\delta_\rho=0.02$, $\kappa_\rho=8.0$.
Source:
(circular) $p^\star(t)=[2,1]^\top + 1.1[\cos(0.012t),\sin(0.012t)]^\top$;
(drifting) $p^\star(t)=[2,1]^\top+[0.010,0.006]^\top t\\+[0.8\sin(0.018t+\pi/5),0.5\sin(0.011t+\pi/3)]^\top$;
(irregular) $p^\star(t)=[0.5,1.0]^\top+[\sin(0.010t)+0.7\sin(0.021t+0.6)\\+0.25\sin(0.037t+1.1),\;
0.5\cos(0.013t+0.4)+0.5\sin(0.019t+1.7)+0.20\cos(0.031t)]^\top$.
(a)--(c) sensor trajectories under three moving-source scenarios;
(d)--(f) tracking error $|p_s-p^\star(t)|$ and adaptive probing envelope $\rho_\varepsilon(Y)$.
}
\label{fig:X6_moving_tracking}
\end{figure*}

Fig.~\ref{fig:X6_moving_tracking} evaluates the adaptive
dual-channel design under three source motions:
circular, drifting, and irregular, as shown in
Fig.~\ref{fig:X6_moving_tracking}(a)--(c).
The signal field is
\(F(q)=\exp(-0.08|q|^2)\), where
\(q=p_s-p^\star(t)\).
For \(r=0.5\), the common compact initial-error set
\(\mathcal K\) is chosen with
\(q_K=1.001\max\{r,\max_i|p_s(0)-p_i^\star(0)|\}
=6.9586\), yielding
\(\bar\nu(r,\mathcal K)
=2\lambda_K(0.08)q_K e^{-0.08q_K^2}
\approx0.0296\), where \(\lambda_K=1.28\).
The maximum source speeds are \(0.0132\),
\(0.0249\), and \(0.0293\), respectively,
all below this bound.
Across all three cases, the sensor trajectory remains close to the moving
source path, and the tracking error stays bounded without visible error growth
or oscillatory amplification.

Fig.~\ref{fig:X6_moving_tracking}(d)--(f) further shows the evolution of the
tracking error \(|p_s(t)-p^\star(t)|\) together with the adaptive probing
envelope \(\rho_\varepsilon(Y)\). In all cases, the tracking error enters a
bounded regime after an initial transient. The adaptive probing envelope increases when the measurement mismatch becomes
larger and decreases as the trajectory approaches the source, reflecting the
state-dependent modulation effect.
Overall, the results show that the drift-free dual-channel structure combined
with adaptive probing maintains a bounded tracking tube around slowly moving
source trajectories, without requiring access to \(p^\star(t)\) or its
derivative.

\section{Conclusion}
\label{sec:Conclusion}
This paper developed a dual-channel extremum-seeking framework for
nonholonomic source seeking using only local scalar measurements.
The unified averaged formulation separates nominal drift from
complementary longitudinal and transverse gradient-related
corrections generated by the translational and steering channels,
while a steering-only specialization illustrates the effect
of persistent forward motion. For the nonnegative-speed implementation, the
positive speed offset leads to structured residual motion, which was
characterized through reduced averaged dynamics and a practical
residual-radius bound for the original high-frequency system.
For bidirectional motion, the drift-free dual-channel design removes
the nominal drift and achieves global uniform asymptotic stability of the averaged system
and semi-global practical convergence of the original
high-frequency system under general smooth signal-field assumptions.
Nonlinear measurement feedback and adaptive probing were further
incorporated to
regulate the effective correction gain, improve transient
performance, and attenuate near-source probing oscillations.
The adaptive design was also extended to slowly moving sources,
for which semi-global practical tracking was established.
Simulation results supported the theoretical analysis and illustrated
the effectiveness of the proposed designs.

Future work will extend the theoretical analysis to
more complex signal fields, particularly nonconvex
fields with multiple local extrema. The dual-channel
framework will also be investigated in three-dimensional
nonholonomic and underactuated systems, where more
complex attitude dynamics and sensor geometry arise.
Building on these developments, multi-agent source
seeking for static and slowly moving sources will be
explored by incorporating distributed measurements,
communication constraints, and cooperative tracking.
Further research will address practical implementation
challenges, including actuator bandwidth and saturation,
measurement noise, and communication delays.

\appendix
\section{Lie-Bracket Derivation of the Unified Averaged System}
\label{app:lie_bracket}
This appendix provides the Lie-bracket derivation of the unified averaged
system used in the main text. The derivation is performed based on the
complete closed-loop state, including the vehicle position, heading angle,
and filter state.
Consider the unified dual-channel controller
\begin{equation}
\begin{aligned}
v
&=
v_n
+
\sqrt{\omega_v}
\left(
a_v\cos(\omega_v t)
+
c_v\phi(Y)\sin(\omega_v t)
\right),
\\
u_\theta
&=
u_n
+
\sqrt{\omega_\theta}
\left(
a_\theta\cos(\omega_\theta t)
+
c_\theta\phi(Y)\sin(\omega_\theta t)
\right),
\end{aligned}
\label{eq:app_unified_controller}
\end{equation}
where the filtered measurement \(Y\) and the sensor position \(p_s\) are
defined in \eqref{eq:filtered_signal} and \eqref{eq:sensor_position},
respectively.
Define the complete state as
\(
X=(p^\top,\theta,\xi)^\top .
\)
The closed-loop system can be expressed in the input-affine form
\begin{equation}
\begin{aligned}
\dot X
={}&
F_0(X)
+
\sqrt{\omega_v}
\left(
F_{v1}(X)\sin(\omega_v t)
+
F_{v2}(X)\cos(\omega_v t)
\right)
\\
&+
\sqrt{\omega_\theta}
\left(
F_{\theta1}(X)\sin(\omega_\theta t)
+
F_{\theta2}(X)\cos(\omega_\theta t)
\right),
\end{aligned}
\label{eq:app_input_affine}
\end{equation}
where the drift term is
\(F_0(X)=(v_n e(\theta),u_n,-h\xi+h f(p_s))^\top\). The translational
perturbation vector fields are
\(F_{v1}(X)=(c_v\phi(Y)e(\theta),0,0)^\top\) and
\(F_{v2}(X)=(a_v e(\theta),0,0)^\top\), while the steering perturbation vector
fields are \(F_{\theta1}(X)=(0,c_\theta\phi(Y),0)^\top\) and
\(F_{\theta2}(X)=(0,a_\theta,0)^\top\).
We adopt the Lie-bracket convention
\([F_i,F_j]=DF_jF_i-DF_iF_j\).
For the input pair
\(F_1\sin(\omega t)+F_2\cos(\omega t)\),
the averaged correction is
\(-\frac12[F_1,F_2]\).
Under the frequency selection condition introduced in the main text,
the mixed-frequency Lie-bracket terms vanish in the averaged dynamics.
Therefore, only the brackets generated by each perturbation channel need to
be considered.
For the perturbation pair defined in \eqref{eq:app_input_affine}, the
translational-channel Lie-bracket contribution is
\[
-\frac12[F_{v1},F_{v2}]
=
\bigl(
k_v\phi'(Y)(\nabla f(p_s)^\top e(\theta))e(\theta),
0,0
\bigr)^\top,
\]
where \(
k_v=\frac{a_vc_v}{2}.
\)
For the steering channel, the dependence of \(Y\) on the heading angle is
\[
\frac{\partial Y}{\partial\theta}
=
\nabla f(p_s)^\top
\frac{\partial p_s}{\partial\theta}
=
R\nabla f(p_s)^\top e_\perp(\theta).
\]
Moreover, \(\partial Y/\partial\xi=-1\).
Since all perturbation vector fields have zero
filter-state components, derivatives with respect
to \(\xi\) do not contribute to their Lie brackets.
Thus, the washout filter introduces no additional
direct Lie-bracket correction, and its averaged
dynamics retain the form
\(\dot{\bar\xi}=-h\bar\xi+hf(\bar p_s)\).
Using this relation and collecting the nonzero terms, one obtains
\[
-\frac12[F_{\theta1},F_{\theta2}]
=
\bigl(
0,
\tfrac{a_\theta c_\theta R}{2}\phi'(Y)
\nabla f(p_s)^\top e_\perp(\theta),
0
\bigr)^\top .
\]
Combining the drift term and the averaged Lie-bracket contributions gives the
unified averaged dynamics
\begin{equation}
\begin{aligned}
\dot{\bar p}(t)
&=
v_n e(\bar\theta(t))
+
k_v\phi'(\bar Y)
\bigl(
\nabla f(\bar p_s)^\top e(\bar\theta(t))
\bigr)
e(\bar\theta(t)),
\\
\dot{\bar\theta}(t)
&=
u_n
+
\frac{a_\theta c_\theta R}{2}
\phi'(\bar Y)
\nabla f(\bar p_s)^\top
e_\perp(\bar\theta(t)),
\\
\dot{\bar\xi}(t)
&=
-h\bar\xi(t)
+
h f(\bar p_s(t)),
\end{aligned}
\label{eq:app_unified_average}
\end{equation}
where
\(
\bar p_s(t)=\bar p(t)+Re(\bar\theta(t)),
\)
and
\(
\bar Y(t)=f(\bar p_s)-\bar\xi(t) .
\)
Furthermore, differentiating the sensor position and substituting
\eqref{eq:app_unified_average} yields
\begin{equation}
\begin{aligned}
\dot{\bar p}_s(t)
=&
d_0(\bar\theta(t))
+
k_v\phi'(\bar Y)
\bigl(
\nabla f(\bar p_s)^\top e(\bar\theta(t))
\bigr)
e(\bar\theta(t))
\\
&+
k_\theta\phi'(\bar Y)
\bigl(
\nabla f(\bar p_s)^\top
e_\perp(\bar\theta(t))
\bigr)
e_\perp(\bar\theta(t)),
\end{aligned}
\label{eq:app_sensor_average}
\end{equation}
where
\(
d_0(\bar\theta(t))
=
v_n e(\bar\theta(t))
+
Ru_n e_\perp(\bar\theta(t)),
\)
and
\(
k_\theta=\frac{a_\theta c_\theta R^2}{2}.
\)
\bibliographystyle{auto_refs}        
\bibliography{reference}
\end{document}